\documentclass[traditabstract]{aa} 
\usepackage{txfonts}
\usepackage{graphicx}
\usepackage{longtable}
\usepackage{natbib}
\usepackage{pdflscape}
\usepackage[colorlinks=true,citecolor=blue,linkcolor=magenta,urlcolor=blue]{hyperref}
\usepackage[T1]{fontenc}

\begin{document}

\title{Hot subdwarf stars in wide binary and triple systems}

\author{S.~Geier \inst{1}
    \and F.~Mattig \inst{1}
    \and M.~Pritzkuleit \inst{1}
    \and H.~Dawson \inst{1}
    \and U.~Heber \inst{2}
    \and M.~Dorsch \inst{1}
    \and A.~Bhat \inst{1}
    \and A.~Gebhardt \inst{2}
    \and H.~P.~Preece \inst{3,4}
    \and I.~Pelisoli\inst{5}
    \and F.~Molina \inst{1,6}
    \and C. S.~Jeffery \inst{7}}

\offprints{S.\,Geier,\\ \email{sgeier@astro.physik.uni-potsdam.de}}

\institute{Institut f\"ur Physik und Astronomie, Universit\"at Potsdam, Haus 28, Karl-Liebknecht-Str. 24/25, D-14476 Potsdam-Golm, Germany
\and Dr.~Karl~Remeis-Observatory \& ECAP, Astronomical Institute, Friedrich-Alexander University Erlangen-Nuremberg, Sternwartstr.~7, D 96049 Bamberg, Germany 
\and Department of Astrophysics/IMAPP, Radboud University, P O Box 9010, NL-6500 GL Nijmegen, The Netherlands
\and Instituto de Física y Astronomía, Universidad de Valparaíso, Gran Bretaña 1111, Playa Ancha, Valparaíso 2360102, Chile
\and Department of Physics, University of Warwick, Gibbet Hill Road, Coventry CV4 7AL, UK
\and Dpto. Quimica "Prof. Jose Carlos Vilchez Martin", Facultad de CC Experimentales, Universidad de Huelva, 21007 Huelva, Spain
\and Armagh Observatory and Planetarium, College Hill, Armagh BT61 9DG, UK}

\date{Received \ Accepted}

\abstract{The formation of hot subdwarf stars (sdO/Bs), which are the stripped cores of red giants, is still not understood. It is consensus that binary interactions play a major role. However, current models do not reproduce all the diverse types of sdO/Bs, especially single sdBs. Triple systems are frequently observed among the proposed progenitor stars and theoretical models predict that sdO/Bs should also form through triple evolution. While the majority of those stars is found in post-interaction binaries, a lack of wide, non-interacting binaries was reported. In addition, very few sdO/Bs seem to reside in triple systems. In this study we aim at characterising the population of sdO/Bs in triple and wide binary systems. Combining a literature research with detailed astrometric, spectroscopic and photometric analyses we identify and characterize those systems. In addition, we searched for new candidates within 500\,pc as well as helium-rich sdO (He-sdO) systems residing in wide binaries. Since those He-sdOs are thought to form from mergers of helium white dwarfs, they are also candidates for previous triple evolution. We confirmed 10 sdO/B triple systems, 3 of them with inner binaries that underwent stable Roche lobe overflow, 7 with close post common envelope (CE) binaries. Nine systems are confirmed as wide, non-interacting binaries, while 9 systems could either be triples or wide binaries. The outer companions have separations of $170-63000\,{\rm au}$. The separation distribution differs from the one of main sequence (MS) stars such that sdO/Bs tend to reside in wider binaries including otherwise very rare ultra-wide systems. The far-out companions are MS stars (M3V-F6V) and we argue that the enhanced mass-loss needed to form sdO/Bs might lead to a widening of the outer orbits. In addition, we discovered 33 He-sdO/OBs and two fast rotating sdBs to have unresolved cool MS companions. Correcting for selection effects and based on the observed systems in the volume-complete 500\,pc sample of sdO/Bs, we estimate up to $\sim12\%$ of those stars to reside in hierarchical triple and up to $\sim19\%$ in wide binary systems. In contrast to previous estimates, these fractions are similar to the ones of the proposed progenitor systems on the MS and underline the importance of unbiased, volume-complete samples to determine fundamental parameters of stellar populations.} 

\keywords{stars: subdwarfs -- stars: binaries -- stars: triples}

\maketitle

\section{Introduction \label{sec:intro}}

The hot subluminous stars of types O and B (sdO/B) are located between the early main sequence (MS) and the white dwarf (WD) sequences in the Hertzsprung-Russell diagram and their formation poses a challenge for canonical theories. Hot subdwarfs are found in all Galactic populations, and their observed properties, in particular their very thin or completely absent hydrogen envelopes, are consistent with them being the stripped cores of red giants \citep[see][for reviews]{heber09,heber16,heber24} in transition to the white dwarf sequence. The sdBs are powered by helium fusion in the core and are located on the extreme horizontal branch (EHB), more evolved ones (sdO) by shell burning. 

Such objects can only be formed if the progenitor loses its envelope almost entirely after passing the red-giant branch. Such a substantial stripping is easiest explained by binary mass transfer. And indeed, a large fraction of about one third of the sdB stars are close ($P\sim0.05-10\,{\rm d}$) SB1 binary systems \citep[see][and references therein]{geier22,he25b,dawson26b}, which are formed after a common envelope (CE) phase. The confirmed companions in those close binaries are WDs, low-mass M-type MS stars, and also very low-mass brown dwarfs (BD) \citep{schaffenroth22,schaffenroth23,dawson26b}. Binaries with massive WDs have been found to be progenitor candidates for supernovae type Ia \citep{geier13b,pelisoli21,kupfer22,geier23,mattig26} and sdO/Bs with high space velocities could be surviving companions of such events \citep{geier15a}. Another third of the sdO/Bs are SB2 systems with FGK-type MS companions \citep{ferguson84,stark03} in long-period orbits \citep[$\sim1-4\,{\rm yr}$,][]{vos18a,molina26} and are formed by stripping a red giant via stable RLOF as predicted by theory \citep[e.g.,][]{han02,han03,chen13}. A new class of binaries with similar orbital periods, but compact WD or NS companions has been discovered recently \citep{geier23}. A search for common proper motion (CPM) companions in even wider orbits of the order of hundreds to thousands of au, too wide to have interacted, yielded only a very small number of candidates at odds with the corresponding fractions of MS progenitor systems \citep{pelisoli20}. 

The final third of the sdO/B population does not show any indications of binarity and can therefore not be explained by standard mass-transfer models. Diverse types of merger and single-star scenarios have been proposed to explain these objects. The merger of two helium white dwarfs (He-WDs) leading to the ignition of core helium-burning was proposed as well as mergers of low-mass stars or brown dwarfs with red-giant cores \citep{webbink84,ibentutukov84,politano08,clausen11}. Mixing processes during the merger of He-WDs are consistent with the chemical composition of the subclass of sdOs highly enriched in helium (He-sdOs). Furthermore, radial velocity studies revealed that the large majority of the He-sdOs are non-variable and therefore single \citep{geier22,he25b}. Evidence such as magnetic fields and enhanced carbon abundances in some of those objects point to more diverse types of merger formation channels \citep{dorsch22,pelisoli22,miller22,werner22,dorsch24,pakmor24}.

The formation of sdO/Bs is regarded as a key topic to understand binary evolution and new discoveries along with more extended samples of well-studied stars led to a variety of new theoretical studies quite recently \citep[e.g.][]{temmink23,ge24,ma24,pakmor24}. There remain, however, still serious shortcomings in our understanding of sdO/B formation. The narrow period distribution of the close sdB+dM/BD binaries as well as the presence of low-mass K dwarfs in wide orbits are inconsistent with current binary population synthesis models \citep{han03,vos17,rodriguez25b}. Both wide composite sdB+FGK systems \citep{vos13,vos15} and a few close sdB+WD systems \citep{edelmann05} show significant orbital eccentricities not expected in post mass-transfer systems. The very slow rotation and hydrogen-rich atmospheric composition of the vast majority of the single sdB stars \citep[e.g.][]{geier12,geier22} challenges merger scenarios.

An aspect that has not been thoroughly studied yet is the potential influence of triple evolution on the formation of sdO/Bs. Triple or higher multiple systems are common among MS stars ranging from $\sim10\%$ for Sun-like stars up to several tens of percent for the most massive MS stars \citep[][and references therein]{tokovinin14,offner23}. Star-formation models find that most systems are initially bound, likely in higher-order configurations. Studying the multiplicity of evolved stars such as sdO/Bs allows us to test models of how these systems evolve. It may also bridge the early phase, when stars are still bound in clusters or loose associations, to the field population. 

Due to the instability inherent in the gravitational attraction of three bodies, triples can only be dynamically semi-stable in hierarchical configurations, where an inner binary is orbited by an outer tertiary with a separation several times higher than the separation of the inner binary. Stellar evolution, which can be accompanied by mass-loss and transfer of mass and/or angular momentum (e.g. via Zeipel-Lidov-Kozai oscillations), can change such a configuration and lead to a multitude of dynamical effects including enhanced mass transfer and higher merger rates, but also instabilities leading to the destruction of the systems \citep[see][and references therein]{toonen20}. It is expected that $25-40\%$ of the potential sdO/B progenitor systems should reside in hierarchical triple systems \citep{preece22}.

\begin{figure}
\begin{center}
\includegraphics[width=9cm]{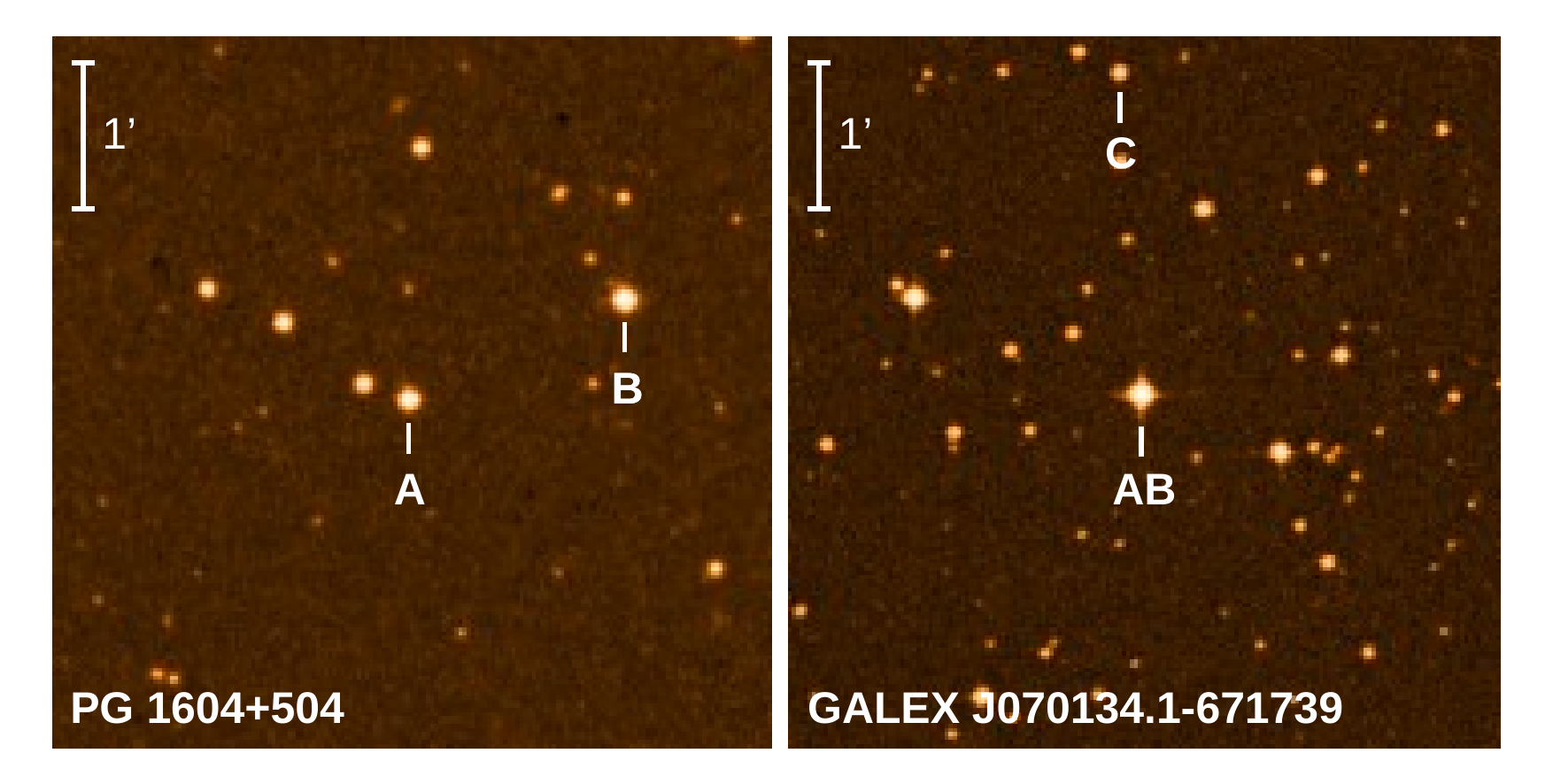}
\caption{Left panel: Sky chart taken from the Digitized Sky Survey showing the two components of PG\,1604+504. Right panel: Similar sky chart showing the components of GALEX\,J070134.1$-$671739.} 
\label{charts}
\end{center}
\end{figure}

\citet{clausen11} were among the first to point out, that sdB+FGK systems could result from hierarchical triples, where the sdB formed by the merger of the inner binary. As a consequence, they predicted the FGK-type companions to be in orbits too wide to allow an interaction with the sdO/B progenitors. Subsequently, it was shown that the large majority of the composite systems are in closer orbits \citep{vos18a,pelisoli20,molina26} and that the binary RLOF scenario is able to explain their properties \citep{chen13} without invoking a third body. Tertiaries have been detected around the EL\,CVn systems, another type of stripped post-RLOF stars closely related to the sdO/Bs, where hot and still bloated pre-He-WDs are in close orbits around A-type MS stars. In this case, the tertiaries have been theoretically confirmed to play a key role for the formation of these close binaries \citep{lagos20}. Subsequently, \citet{parsons23} and \citet{lagosvilches24} found even more evidence that stripped pre-He-WDs in close binaries with MS or subgiant companions have a high frequency of actually residing in hierarchical triples.

\citet{preece22} presented the first systematic theoretical study of evolutionary pathways for sdO/B stars originating from hierarchical triples based on population synthesis. They found that a multitude of different evolutionary channels lead to sdO/B formation. While the rate of sdOB formation is consistent with or without taking into account triples, the outer tertiaries strongly influence which systems are stripped. Higher order systems are more likely to interact than binaries leading to a significant shuffling of which systems in a population become sdO/Bs. Those sdO/Bs can either still reside in triple systems after stable or unstable mass transfer in the inner binary, but the systems can also have evolved to close or wide binaries by ejecting the tertiary, merging of the inner binary, triple CE evolution, CE merger of the inner binary, or destruction of low-mass companions in a CE. The hot subdwarfs may remain as single stars after merging the inner binary and ejecting the tertiary. Merger events may also produce supernovae. The distributions of tertiary masses and separations in the triple progenitor systems are very wide. Massive tertiaries, which evolve to WDs, NS or BHs well before the sdO/Bs are formed, are possible as well. The properties of the binaries produced by triple evolution should differ from the ones originating from binary evolution. In addition, new channels specific to triple evolution, such as triple CE, where the evolved outer tertiary engulfs the inner binary, have been identified. So far, only very few triple systems with sdO/B components have been reported in the literature \citep{heber02,farihi05,barlow14,geier15b,kupfer15,pelisoli20,otani22,lei23,schaffenroth23,he25b,deshmukh26}.

The aim of this study is to compile the complete sample of sdO/Bs observed in triple systems to date and determine the properties of this population. Along with that, we also study the population of sdO/Bs in wide, non-interacting binary systems. The main data sources and analysis methods are outlined in Sect.~\ref{analysis} followed by a discussion of the individual triple and binary systems (Sect.~\ref{individual}). The properties of those systems are then wrapped up in Sect.~\ref{properties}. Based on the local volume-complete sample of sdO/Bs we determine the fractions of those objects (Sect.~\ref{fractions}). In Sect.~\ref{post-merger} we present a new sample of He-sdOs and fast rotating sdBs with cool companions as candidates for previous triple evolution. The discussion and conclusion section is then followed by a small outlook. The appendix provides supplementary material and a discussion of candidates for triples and wide binaries as well as objects proposed in the literature, but discarded after our re-analysis.

\section{Data sources and analysis methods}\label{analysis}

We performed an extensive literature search and checked the triple candidates reported using archival data. Parallaxes and proper motions from Gaia DR3 \citep{gaia23b} were compared to verify the physical association of the components. If reliable Gaia parallaxes with uncertainties $<20\%$ were available, we considered sources with proper motions consistent within $3\sigma$ of the sdO/Bs as companion candidates \citep[see also][]{fouesneau19,pelisoli20,culpan25}. In addition, we adopted the approach outlined in detail by \citet{elbadry18,elbadry21} and require the difference in proper motion of the stars to be consistent with a bound Keplerian orbit assuming that the projected separation is within a factor of two of the semimajor axis. While \citet{elbadry18,elbadry21} assume a constant total mass of the binaries to be checked, we adopt the actual masses of the components (see Sect.~\ref{individual}) and calculate the maximum angular orbital motion $\Delta \mu_{\rm orbit}$ in ${\rm mas\,yr^{-1}}$ using a generalized version of the relation adopted by \citet{elbadry18,elbadry21}: $\Delta \mu_{\rm orbit}\leq0.199\sqrt{M_{1}+M_{2}}\varpi^{3/2}\Delta \theta^{-1/2}$, where $M_{1/2}$ are the masses of the two components in solar units, $\varpi$ the parallax in ${\rm mas}$ and $\Delta \theta$ the projected angular separation in arcsec. CPM pairs are regarded as confirmed, if the difference in total proper motion between the stars is within $3\sigma$ of $\Delta \mu_{\rm orbit}$.

In addition to checking known candidates, we performed a new search for CPM pairs focusing on the confirmed sdO/Bs in the volume-complete $500\,{\rm pc}$ sample of \citet{dawson24,dawson26a} as outlined in \citet{pelisoli20}, but using Gaia DR3 data. We selected all sources within a fixed radius of $300\,{\rm arcsec}$ around each of the 305 sdO/Bs in the sample, which had parallaxes with uncertainties $<20\%$, clean astrometry with renormalised unit weight errors (RUWE, proxy for a deviation from a single star astrometric solution) of less than $1.4$, and which fulfilled the criteria described above. We also checked the sample of triple candidates detected by \citet{heber02} with HST. The authors obtained high-angular resolution images ($\sim0.05\,{\rm arcsec}$) with HST/WFPC2 in PC mode using the F675W filter, which is very similar to the  Johnson-Cousins R-band, for a small sample of 19 sdO/Bs.

To exclude spurious detections of objects comoving in clusters and moving groups, we cross-matched the stars with the open cluster catalog of \citet{hunt24}. The widest CPM pair in our sample (GALEX\,J070134.1$-$671739) is $\sim1.1^\circ$ away from the young ($\sim 14^{+6.9}_{-6.6}$ Myr old) moving group HSC\,2247, which has 46 members, with $50$\% of them being within $1.46^\circ$. However, none of the CPM partners has proper motions consistent with the values of the moving group within $5\sigma$. The parallax of the binary of $2.1771 \pm 0.0254\,{\rm mas}$ matches the parallax of the moving group ($2.3767\pm 0.0849\,{\rm mas}$) within $2\sigma$. The dynamical evidence coupled together with the young age of the moving group confirms that they are not correlated. Apart from this star, the wide binaries KIC 6188286 and UCAC4 190-121347 are near open clusters and a moving group, respectively, but their astrometric parameters imply that they are only chance alignments. None of the other confirmed sdO/Bs are close to a known moving group or an open cluster. \citet{elbadry21} did an independent search for clusters and removed clusters members. This catalogue contains 12 of the objects discussed here.

If confirmed, we calculated the CPM pair separations using Gaia-parallax or spectrophotometric distances as well as measured separation angles. We crossmatched our sample with the extensive CPM pair catalogue of \citet{elbadry21}, which yields consistent results for the matching sources. On top of that, \citet{elbadry21} estimated the chance alignment probabilities with the dimensionless parameter $\Re$ and classified pairs with $\Re \leq0.1$ as high confidence binaries. All of the sources in our sample also listed in \citet{elbadry21} have much smaller probabilities to be chance alignments ($\Re=0.000001-0.00937$). 

To analyse cool companions to sdO/Bs we used the spectral energy distribution (SED) fitting routine described in \citet{heber18}. This method compares apparent multi-band magnitudes collected from various catalogues with synthetic SEDs. A complete list of the queried catalogues ranging from the ultraviolet to the infrared range is provided by \citet{culpan24}. Interstellar extinction was modelled using the prescription of \citet{fitzpatrick19}. The routine fits synthetic SEDs to the observations taking into account contributions by two stars if needed to improve the fit. In this way cool companions to sdO/Bs can be detected and characterised even if the two components are not resolved (see Fig.~\ref{ton139_sed} for an example). To model the cool companions we used the PHOENIX grid \citep{husser13}. Details about the grids to fit the sdO/B components can be found in \citet{heber18,heber26b}. The cool companions were classified based on their effective temperatures and luminosities as derived from the SED analysis and assigned a spectral type using the conversion table provided by \citet{pecaut13}\footnote{Table from 2022 provided here: http://www.pas.rochester.edu/\\ $\sim$emamajek/EEM$\_$dwarf$\_$UBVIJHK$\_$colors$\_$Teff.txt}.

In cases, where the components remain unresolved, only upper limits can be provided for their angular and absolute separations. The angular resolution of Gaia is $\sim0.2\,{\rm arcsec}$. The ability to resolve sources, however, depends on several factors outlined in detail by \citet{elbadry24}. The most important one is the magnitude contrast between the components $\Delta G$. Furthermore it has to be pointed out that the requirement to have good $G_{\rm BP}-G_{\rm RP}$ colours, which is always fulfilled by selection in the catalogue used in this work \citep{culpan22} decreases the effective resolution. Assuming that the contrast of the unresolved companions is similar to the one of the confirmed triples and wide binaries (see Sect.~\ref{individual}) we adopt a range of $\Delta G\sim0-4\,{\rm mag}$. According to Fig.~2 in \citet{elbadry24}, this corresponds to an actual resolution of only $\sim2.5\,{\rm arcsec}$, which we adopt as upper limit for a companion to an sdO/B to remain unresolved. 

\begin{figure}
\includegraphics[width=9cm]{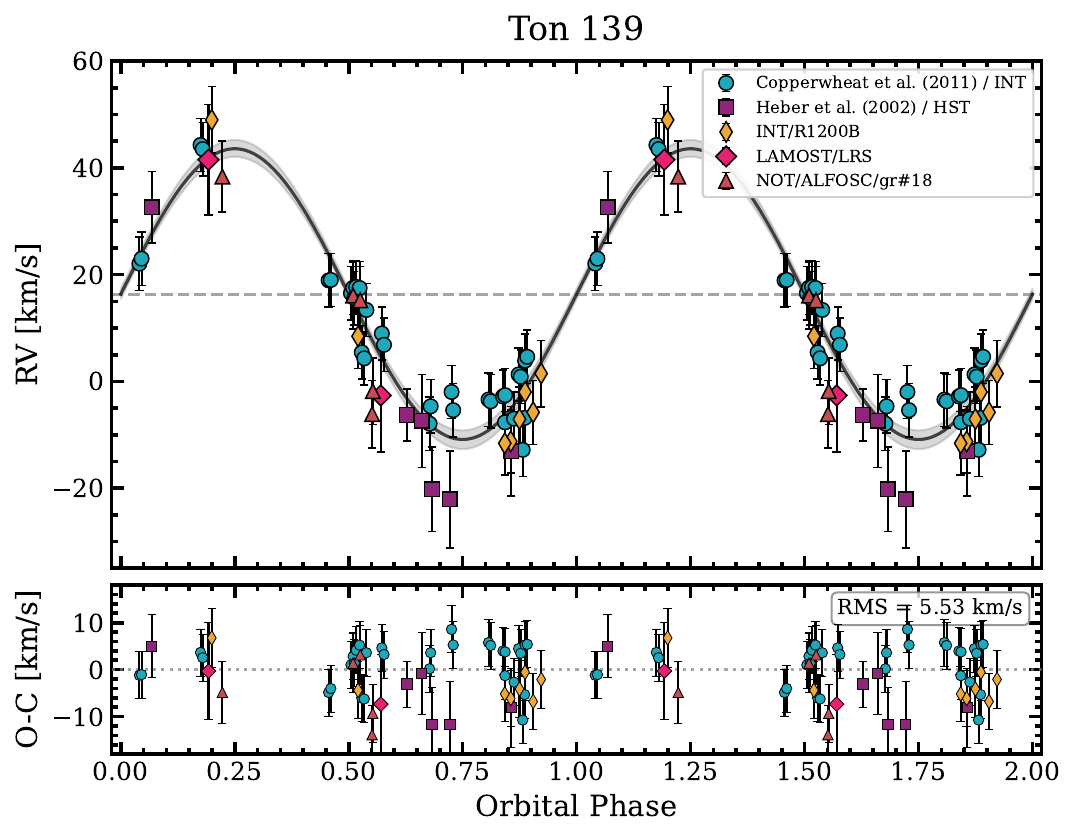}
\includegraphics[width=9cm]{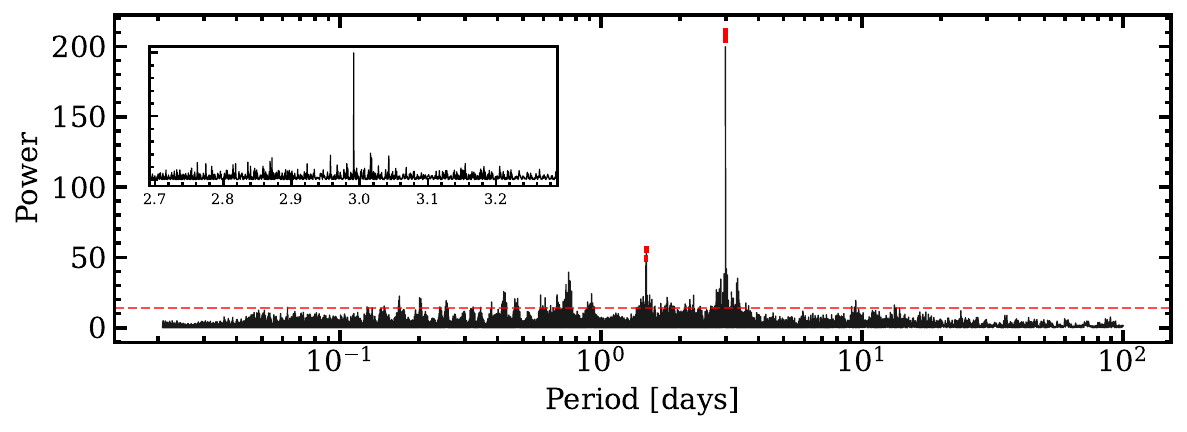}
\caption{Upper panel: Phased RV-curve of TON\,139AB with RV measurements colour-coded by the instruments used to obtain them. The best-fit sinusoidal model is plotted as solid black line with the uncertainty marked as grey area. Middle panel: Residuals of the phased RV curve with respect to the best-fit model. Lower panel: Power as defined by \citet{dawson26b} plotted against period. The most significant solutions are marked in red and the dashed red line marks the noise level, below which periodicities are not significant. The inset shows a zoom around the most significant peak.} 
\label{ton139_orbit}
\end{figure}

\begin{figure}
\includegraphics[width=9cm]{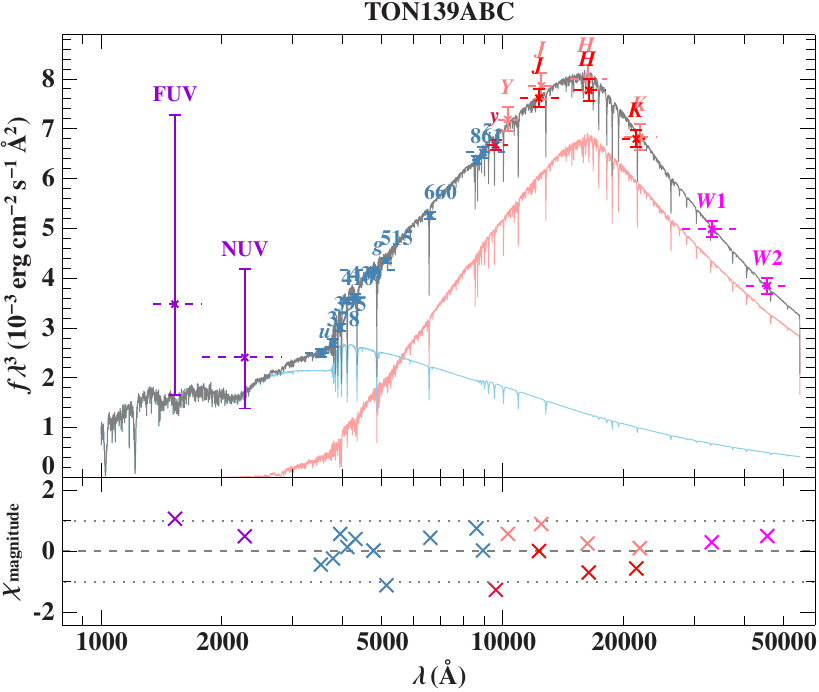}
\caption{Fit of the SED of TON\,139ABC. The plot consists of two panels; the upper one compares the observed fluxes to the synthetic SED. To ease the slope of the distribution the flux is multiplied by the wavelength to the power of three. Photometric fluxes are displayed as data points coloured to mark different surveys \citep[for a list of the photometric surveys used see][]{culpan24} with their respective uncertainties and filter widths (dashed lines). The best-fit models are drawn as gray full drawn lines, with the contribution from the sdB in blue and that from the cool companion in orange (the close WD component does not contribute significantly to the flux). Residuals of the fit are shown below.} 
\label{ton139_sed}
\end{figure}

Radial velocity (RV) variations are another way to identify hierarchical triples. While the sdO/B primaries in close post-CE binaries show RV variations of $\Delta RV\sim50-800\,{\rm km\,s^{-1}}$ \citep[e.g.][]{schaffenroth22}, the corresponding variations in sdB+FGK composite binaries are much smaller ($\Delta RV\sim10-40\,{\rm km\,s^{-1}}$) and detectable only over timebases of several months \citep[e.g.][]{molina26}. Resolved CPM companions are in orbits so wide and with periods so long that RV variations are very small and not detectable with most spectrographs.

To search for close RV-variable binaries, we checked the literature, archival spectra, and RV measurements in the literature. Main sources of spectroscopic data were the archives of the Large Sky Area Multi-Object Fiber Spectroscopic Telescope (LAMOST) and the Sloan Digital Sky Survey \citep[SDSS][]{abdurrouf22}. In a dedicated follow-up run to check some triple candidates for RV variability spectra were taken with the Alhambra Faint Object Spectrograph and Camera (ALFOSC) at the Nordic Optical Telescope (NOT) from February 5 to 8, 2025 and another spectrum on April 27, 2026. The ALFOSC spectra cover a wavelength range from $3400-5350\,{\rm \AA}$ with a resolution of $2.2\,\,{\rm \AA}$. These spectra were reduced and barycentrically corrected using the Multi-Instrument Data Input Reducer (MIDIR\footnote{MIDIR is available at \url{https://github.com/Fabmat1/MIDIR}}) pipeline. Additional spectroscopic data used for our analyses is described in sections describing the individual objects.

We derived atmospheric parameters by fitting synthetic spectra to the data as described in \citet{irrgang14}. The model spectra were calculated using combined LTE and non-LTE model grids computed with the \textsc{Atlas/Detail/Surface} (ADS) stellar atmosphere and spectral synthesis codes \citep[][and references therein]{irrgang21}. This grid of so-called "2nd generation Bamberg models" is described by \citet{heber26b} and has recently been applied to large samples of hot subdwarf stars \citep{dawson26a,latour26,heber26b}. Systematic uncertainties were estimated as described by \citet{dawson26a} and added in quadrature to the statistical uncertainties. Combining the spectroscopic surface gravity with the angular diameter and parallax as described in \citet{heber18}, we also determine the masses of the sdO/Bs in single-lined systems.

Radial velocities (RVs) were obtained by fitting the synthetic model template to all the barycentrically corrected spectra. To take systematic uncertainties into account we added $15\,{\rm km\,s^{-1}}$ in quadrature to the statistical uncertainties. For each star we calculate the inverse-variance weighted mean velocity from all measured epochs. Assuming this mean velocity to be constant, we calculate the $\chi^{2}$. Comparing this value with the $\chi^{2}$-distribution for the appropriate number of degrees of freedom we calculate the probability $p$ of obtaining the observed value of $\chi^{2}$ or higher from random fluctuations around a constant value. The detection of RV variability is considered to be significant, if the false-detection probability $p$ is smaller than $0.01\%$ ($\log{p}<-4.0$). Some of the cool and resolved companions have RV measurements obtained by fitting model spectra to the Gaia high-resolution near-infrared RVS spectra. Only one RV per star determined from a mean spectrum coadded from individual spectra taken at different epochs is provided in the Gaia DR3 catalogue \citep{gaia23a,recio23}. 

To search for light-curve (LC) variations induced by close binarity such as eclipses, reflection effects or ellipsoidal variations with properties typical for close sdO/B binaries  \citep{schaffenroth22} we checked all targets for light-curve variability in the literature, by querying all available variability catalogues using the Vizier service, and checking archival light curve data mostly from the Transiting Exoplanet Survey Satellite \citep[TESS,][]{ricker15}, the Zwicky Transient Facility \citep[ZTF,][]{bellm19}, and Asteroid Terrestrial-impact Last Alert System \citep[ATLAS,][]{tonry18}. 

\section{Hot subdwarfs stars in triple and wide binary systems}\label{individual}

Our literature research and analysis results in four categories of objects: Confirmed triple systems, candidates for triple systems, confirmed wide binaries, and previously proposed candidates for triples or wide binaries, which we identified as false detections.

The confirmed and candidate triples are further classified. If the objects show RV variations in multi-epoch spectra or lightcurve variations indicative of close binarity, we regard them as post-CE triples. Composite sdB binaries showing RV variations too high to be consistent with the ones typically detected for wide sdB+MS binaries \citep[e.g.][]{vos18a} are categorized similarly. In some cases sdBs exhibit composite spectra, but the spectral types of the companions visible in the SED do not match the one of the very close CPM companions observed \citep[e.g.][]{heber02}. Those objects are classified as post-RLOF triples. If inner binaries containing the sdO/Bs can be excluded, we classify the systems as confirmed wide binaries.

In the following sections we discuss all objects individually. Tables~\ref{tab:triples} \&  \ref{tab:wide} provide on overview. The most important astrometric and photometric properties are summarized in Table~ \ref{tab:triples_wide} as well as the spectroscopic and spectrophotometric properties in Tables~\ref{tab:spectro} and \ref{tab:rescomp} (see also Fig.~\ref{tefflogg}). The triple candidates (see Table~\ref{tab:triple_cand}) and discarded objects are discussed in Sects.~\ref{candidates} and \ref{discarded}, respectively. 

\subsection{Confirmed triple systems}

PG\,1718+519 has been identified as composite sdB binary by \citet{theissen95} and classified as sdB+G4V by \citet{barlow12}. \citet{heber02} resolved an additional, slightly fainter source with $\Delta \theta=0.24\pm0.05\,{\rm arcsec}$ and a magnitude contrast of $0.8\,{\rm mag}$. The apparent magnitude of the resolved object $m_{\rm F675W,2}\simeq14.75\,{\rm mag}$ can be calculated using $m_{\rm F675W,2}=m_{\rm F675W,tot}+\Delta m_{\rm F675W}+2.5\log_{10}{(1+10^{-0.4\Delta m_{\rm F675W}})}$, where $m_{\rm F675W,total}=13.53\,{\rm mag}$ was determined with an aperture of $0.5\,{\rm arcsec}$ encompassing both objects by \citet{heber02}. \citet{barlow12} detected small RV variations of the order of ${\rm km\,s^{-1}}$ in time-resolved spectra of the cool companion. Such variations are not expected for a resolved companion, but are consistent with typical post-RLOF sdB+FGK type binaries, proving that the resolved source is not the G4V star seen in the spectra. PG\,1718+519 has no parallax measured by Gaia and the composite nature of the spectrum renders a spectroscopic distance determination uncertain. We therefore use Fig.~15 in \citet{dawson24} comparing modelled SEDs of composite sdB binaries to observations to estimate the absolute magnitude of a typical sdB+G4V binary to $M_{\rm G}\sim4.5\,{\rm mag}$. The apparent magnitude of the binary is $m_{\rm F675W,1}=m_{\rm F675W,2}-\Delta m_{\rm F675W}\simeq13.95\,{\rm mag}$. To estimate the $m_{G}$ of the binary we cannot just take the Gaia measurement, because this includes the flux of the tertiary as well. Instead, we determine the $G-R$ correction from the spectroscopically similar sdB+G binary BPS\,CS\,22890$-$0074 \citep{molina26} to be $-0.21\,{\rm mag}$ neglecting the small reddening of $E(B-V)=0.02\,{\rm mag}$. This leads to $m_{G,1}\sim13.7\,{\rm mag}$ for the binary and using the distance modulus $d=10^{\frac{m_{G}-M_{\rm G}+5}{5}}$ we estimate $d\sim690\,{\rm pc}$. The absolute magnitude of the resolved object would then be $M_{\rm F675W,2}\sim5.3\,{\rm mag}$ consistent with a G9-K1V MS star. We conclude that PG\,1718+519 is a hierarchical triple with post-RLOF inner binary (PG\,1718+519AB) and a typical separation around an au and an outer tertiary (PG\,1718+519C) separated by $a_{\rm out}\sim170\,{\rm au}$. 

TON\,1281 has been identified as composite sdB binary by \citet{jeffery98} and further classified as sdB+G1V by \citet{barlow12}. \citet{heber02} detected a resolved object with an angular separation of $\Delta \theta=0.22\pm0.05\,{\rm arcsec}$ and a brightness difference of $\Delta m_{\rm F675W}=3.7\,{\rm mag}$ with respect to the primary source. Since a G1V star has a brightness similar to an sdB in the optical, the resolved object cannot be the secondary seen in the spectrum and the SED. Using the same approach as described in the last paragraph, we calculate $m_{\rm F675W,2}\simeq17.0\,{\rm mag}$ and from the distance modulus we can estimate an absolute magnitude $M_{\rm F675W,2}\simeq7.5\,{\rm mag}$ using the parallax distance of TON\,1281. The reddening in the line of sight is again small ($E(B-V)=0.02\,{\rm mag}$) and therefore neglected. This corresponds to an MS star with spectral types K7-9V. We therefore conclude that TON\,1281 is a hierarchical triple with a post-RLOF sdB+G1V inner binary (TON\,1281AB) with a separation of the order of $1\,{\rm au}$ and an outer tertiary (TON\,1281C) of K7-9V type separated by $a_{\rm out}=176\pm41\,{\rm au}$.

TON\,139 was recognized as composite sdB binary by \citet{green97} and classified as sdB+F8V \citep{barlow12}. It was the first sdB suspected to be in a triple system, because \citet{heber02} not only detected a resolved secondary object with $\Delta \theta=0.32\pm0.05\,{\rm arcsec}$ and magnitude contrast $\Delta m_{\rm F675W}=0.8\,{\rm mag}$, but also significant RV variations ($\sim55\,{\rm km\,s^{-1}}$) of the sdB component, while the RV of the cool companion remained constant. The first orbital solution of the inner binary was derived by \citet{copperwheat11}. We took additional time-resolved spectroscopy and refined the orbital solution of the inner binary performing an analysis as described in \citet{dawson26b}. The steps include a period search in RV time-series using a generalized Lonb-Scargle periodogram, a filtering to exclude unphysical orbital solutions, a significance assessment using a $\chi^{2}$-based power by fitting sinusoidal models for circular Keplerian orbits, and the determination of uncertainties via Markov Chain Monte Carlo (MCMC) sampling. The orbital parameters are $P=2.991267\pm0.000002\,{\rm d}$, $K=27.24\pm0.45\,{\rm km\,s^{-1}}$, and $\gamma=16.36_{-0.92}^{+0.99}\,{\rm km\,s^{-1}}$ (see Fig.~\ref{ton139_orbit}). TON\,139 also lacks a Gaia parallax and we therefore use a similar method as described above to estimate its distance. We adopt $M_{\rm G,1}\sim4.0\,{\rm mag}$ as absolute magnitude for a sdB+F8 binary \citep{dawson24}, neglect the very low reddening $E(B-V)=0.008\,{\rm mag}$ and can use the Gaia $m_{\rm G,1}=13.24\,{\rm mag}$ encompassing both visible components in this case. The distance is then estimated to $d\sim700\,{\rm pc}$. We performed an SED analysis prescribing this distance and confirm the companion to be an F5-9V MS star. TON\,139 is therefore a hierarchical triple with an inner close post-CE sdB+WD binary (TON\,139AB) and an outer tertiary (TON\,139C) separated by $a_{\rm out}\sim220\,{\rm au}$.

GALEX\,J175340.5$-$500741 was identified as composite sdB+F7V binary and spectroscopically analysed by \citet{nemeth12}. While \citet{kawka15} neither detected significant variations in the RVs nor variations in an ATLAS light curve of this object, \citet{schaffenroth23} reported the discovery of a clear reflection effect signal in the TESS LC  with an amplitude of $6\%$ and a short period of $0.090740\,{\rm d}$. This variability was also confirmed independently by two ground-based surveys \citep{ratzloff20,jayasinghe21}. Since the visible F7V companion cannot reside in an orbit that tight and the high RUWE value indicates significant astrometric whobble, \citet{schaffenroth23} classified GALEX\,J175340.5-500741 as candidate triple system consisting of an inner sdB+dM/BD binary (GALEX\,J175340.5-500741AB) and an outer F7V tertiary (GALEX\,J175340.5-500741C). We downloaded seven high-resolution spectra of this star ($R=48000$, $3700-9000\,{\rm \AA}$) taken with the FEROS instrument at the ESO/MPG-2.2m telescope from the ESO archive and detected clear RV variability ($\Delta RV_{\max}=33\pm2\,{\rm km\,s^{-1}}$, $\log{p}=-44$). Phasing the spectra to the ephemeris of the TESS light curve we see a sinusoidal variation. However, the spectra have rather long exposure times of up to $20\,{\rm min}$, which is a significant fraction of the orbital period, and are therefore significantly smeared. The observed RV shift is therefore a lower limit only and an accurate orbital solution cannot be derived. Nevertheless, it is consistent with an inner sdB+dM/BD binary. The visible companion is not resolved in Gaia and our SED analysis confirms it to be of F6-9V type. The field is quite crowded and the astrometry has large uncertainties yielding an upper limit for the outer separation of $a_{\rm out}<2900\,{\rm au}$.

SDSS\,J010113.32+312555.3 appears first as hot subdwarf in \citet{geier17b} and has been spectroscopically analysed by \citet{lei18,luo19,luo21}. We determined spectroscopic parameters typical for an sdB. \citet{uzundag24} detected p-mode pulsations, but no binary induced variations in TESS photometry. However, based on 14 individual spectra we find the sdB to be significantly RV variable ($\log{p}=-5.1$) and find a family of possible orbital solutions with $P\sim2-3\,{\rm d}$ and $K\sim56\,{\rm km\,s^{-1}}$. Assuming $M_{\rm sdB}=0.47\,M_{\rm \odot}$ the minimum mass of the unseen companion is $0.27-0.33\,M_{\rm \odot}$. Since an MS star of that mass would show a detectable reflection effect \citep{schaffenroth22} and no IR excess can be detected in the SED, which rules out MS companions more massive than $0.15\,M_{\rm\odot}$ \citep{dawson26b}., the companion is very likely a WD. We also confirm the CPM companion at $\Delta \theta=6.79065\pm0.00022\,{\rm arcsec}$ found by \citet{pelisoli20} and classify it as M3V based on the SED analysis. We therefore conclude that SDSS\,J010113.32+312555.3AB is very likely a close post-CE sdB+WD, which has an wide companion (SDSS\,J010113.32+312555.3C) at a separation of $a_{\rm out}=3819\pm78\,{\rm au}$.

UCAC4\,349$-$002972 has only recently been identified as hydrogen-rich sdO star \citep{dawson24} and studied in detail by \citet{dawson26a}, who derived typical atmospheric parameters and a typical mass. There is a star of similar brightness, but redder colour close-by ($\Delta \theta=11.12694\pm0.00007\,{\rm arcsec}$), which we were able to verify as astrometrically associated. \citet{dawson26b} revealed the sdO to be in a close binary ($P=7.09\,{\rm d}$, $\gamma=29.6\pm3.8\,{\rm km\,s^{-1}}$) with a minimum companion mass of $0.4\,M_{\rm \odot}$ consistent only with a WD. Gaia DR3 provides the RV of the resolved companion ($26.93\pm1.60\,{\rm km\,s^{-1}}$), again matching the systemic velocity of the sdO binary. The SED of this companion is consistent with an F5-9V star (see Fig.~\ref{seds_candidates}). UCAC4\,349$-$002972 is therefore very likely another triple system consisting of a close sdO+WD binary (UCAC4\,349$-$002972AB) and a wide ($a_{\rm out}=5849\pm207\,{\rm au}$) tertiary (UCAC4\,349$-$002972C).

PG\,0948+041 was recognized as sdB by \citet{green86} and discovered to be a close binary by \citet{kupfer15}, who also determined spectroscopic and orbital parameters ($P=0.4159\pm0.0007\,{\rm d}$, $K=84.4\pm4.2\,{\rm km\,s^{-1}}$, $\gamma=111.1\pm2.5\,{\rm km\,s^{-1}}$). The minimum mass of the unseen companion is $0.23\,M_{\rm \odot}$, which would be consistent with both a low-mass M type star and a WD. Compared to the known sample of close sdB binaries, the overall properties make a WD companion more likely \citep{schaffenroth22}. The star shows an IR excess and spectral features of a cool component in the near-infrared spectrum. According to our SED analysis the companion is a K3-6V star (see Fig.~\ref{seds_candidates}). \citet{kupfer15} measured the RV of the calcium lines associated with the cool companion from several spectra taken close to the minimum of the RV curve and found it to match the systemic velocity of the close binary ($86\pm16\,{\rm km\,s^{-1}}$). We therefore conclude that the close binary (PG\,0948+041AB) has a distant tertiary (PG\,0948+041C). Since there is no resolved source detected, we estimate an upper limit for the separation of $a_{\rm out}<6300\,{\rm au}$. 

FBS\,2253+335 was identified as hot subdwarf by \citet{abrahamian93}, further classified as sdB, and analysed by \citet{lei18,luo19,luo21,dawson26a}, who derived typical atmospheric parameters and also a typical mass \citep{dawson26a}. \citet{dawson26b} detected RV-variations and determined the orbital parameters. FBS\,2253+335 turned out to be the sdB+WD binary with the longest period of $P=21.651\pm0.006\,{\rm d}$ in the 500\,pc sample. The system velocity of $-70.9\pm2.0\,{\rm km\,s^{-1}}$ matches the Gaia RV of the resolved companion ($-72.24\pm1.39\,{\rm km\,s^{-1}}$), first detected by \citet{pelisoli20}. The SED of this companion (FBS\,2253+335C) is consistent with a F9V type star. We can therefore confirm FBS\,2253+335AB to be the inner binary of a hierarchical triple with a separation of $a_{\rm out}=12581\pm233\,{\rm au}$.

EC\,05015$-$2831 has been discovered and classified as sdOB+F binary by \citet{odonoghue13}. The star was found to be variable in TESS with a period of $\sim2\,{\rm d}$, but the cause of the variability could not be determined by \citet{pelisoli20}. An X-ray source is detected at an angular separation of $0.9\,{\rm arcsec}$, which is very likely associated to the optical source \citep{tranin22}. A visual inspection of high-resolution optical spectra in the ESO archive confirmed the classification as sdOB+F and revealed no signs of ongoing activity (e.g. emission features). The resolved tertiary is far away from the X-ray source as well. The origin of the X-rays remains unclear and further investigations are beyond the scope of this study. Our analysis of the resolved companion is consistent with an MS star of spectral type M1V. We conclude that EC\,05015$-$2831AB is the inner binary of the only post-RLOF triple system we identified based on Gaia data. The separation to the tertiary EC\,05015$-$2831C is $a_{\rm out}=11733\pm116\,{\rm au}$.

The first classification of GALEX\,J070134.1$-$671739 as sdB is found in \citet{geier17b} and it has been studied in detail by \citet{dawson24,dawson26a}. Both the position above the EHB in the HRD and the high inferred mass of $0.57\,M_{\rm \odot}$ indicate an intermediate mass star of $\sim4-5\,M_{\rm \odot}$ as progenitor of the sdB \citep{han02,arancibia24}. The detection of a CPM partner was reported by \cite{igoshev20} and we confirmed the astrometric association of the very separated object ($\Delta \theta=136.30337\pm0.00004\,{\rm arcsec}$) with Gaia DR3 (see Fig.~\ref{charts}, right panel). \citet{dawson26b} identified the sdB to reside in a close binary with  $P=2.54387980\,{\rm d}$, $K=96.1\pm3.4\,{\rm km\,s^{-1}}$ and $\gamma=4.1\pm3.2\,{\rm km\,s^{-1}}$. The companion is a quite massive WD with $M_{\rm WD}>0.74\,M_{\rm \odot}$. We have analysed the SED of the CPM partner and the parameters are consistent with a K3-4V type MS star. The Gaia RVS spectrum allowed to determine a radial velocity of $9.51\pm4.56\,{\rm km\,s^{-1}}$, which is consistent with the systemic velocity of the sdB binary providing further proof of the physical association as a hierarchical, ultra-wide, post-CE triple system consisting of a close sdB+WD binary (GALEX\,J070134.1$-$671739AB) and K3-4V star (GALEX\,J070134.1$-$671739B) separated by $a_{\rm out}=62607\pm730\,{\rm au}$. 

\begin{table}
\caption{\label{tab:triples} Confirmed sdO/Bs in triple systems.}
\begin{tabular}{llll}
\hline
\noalign{\smallskip}
Name                         &  type               &  $a_{\rm out}$      \\
                             &                     &  [au]               \\
\noalign{\smallskip}                                                             
\hline                                                                           
\noalign{\smallskip}                                                             
PG\,1718+519                 &  (sdB+G4)+G9-K1     & $\sim170$           \\
TON\,1281                    &  (sdB+G1)+K7-9      & $176\pm41$          \\
TON\,139                     &  (sdB+WD)+F5-9      & $\sim220$           \\
GALEX\,J175340.5$-$500741    &  (sdB+dM)+F6-9      & $<2900$             \\
SDSS\,J010113.32+312555.3    &  (sdB+WD)+M3        & $3819\pm78$         \\
UCAC4\,349$-$002972          &  (sdO+WD)+F5-9      & $5849\pm207$        \\
PG\,0948+041                 &  (sdB+WD)+K3-6      & $<6300$             \\
EC\,05015$-$2831             &  (sdOB+F)+M1        & $11733\pm116$       \\
FBS\,2253+335                &  (sdB+WD)+F9        & $12581\pm233$       \\
GALEX\,J070134.1$-$671739    &  (sdB+WD)+K3-4      & $62607\pm730$       \\
\noalign{\smallskip}
\hline\hline
\end{tabular}
\end{table}

\subsection{Confirmed wide binaries}

CPD$-$73\,420 was reported to be a visual binary by \citet{heintz92}, classified as sdB by \citet{vennes11} and analysed by \citet{nemeth12}. Our SED analysis is consistent with an MS companion of G6-K2 type. The star is not included in any variability catalogue and does not show RV variability. \citet{dawson26b} determine an average RV of $-5\pm20\,{\rm km\,s^{-1}}$ for the sdB (CPD$-$73\,420A), which is consistent with the Gaia RV of the resolved companion ($-19.94\pm2.46\,{\rm km\,s^{-1}}$) within the uncertainties. We therefore regard CPD$-$73\,420 as wide binary system with an outer companion (CPD$-$73\,420B) separated by just $537\pm5\,{\rm au}$ ($\Delta \theta\sim1.7\,{\rm arcsec}$) and therefore very close to the detection limit of Gaia. 

GALEX\,J063952.0+515658 was discovered to be an sdB by \citet{vennes11} and spectroscopically analysed by \citet{nemeth12,lei18,luo19,luo21,dawson26a}. It is also a short-period pulsator \citep{vuckovic12,uzundag24} and no further binary-induced variability was detected. \citet{dawson26b} analysed time-resolved spectra and could not find any significant variations. The RV of the sdB GALEX\,J063952.0+515658A ($118\pm10\,{\rm km\,s^{-1}}$) matches the one of the resolved companion object GALEX\,J063952.0+515658B ($112.94\pm2.61\,{\rm km\,s^{-1}}$) provided by Gaia DR3. The SED parameters of the companion are consistent with a G6-K2V star. We conclude that GALEX\,J063952.0+515658 is a wide binary system with a separation of $a=2306\pm25\,{\rm au}$.

PG\,1618+563B was first classified as sdB by \citet{green86} and discovered to be a composite system as well as a p-mode pulsator \citep{moehler90,silvotti00}. A detailed spectroscopic analysis was performed by \citet{latour26} yielding typical atmospheric parameters and mass. The CPM companion at $\Delta \theta=3.60334\pm0.00006\,{\rm arcsec}$ \citep{pelisoli20} is confirmed in Gaia DR3. In addition to the astrometric parameters also the RVs of the two components match. The RV of the sdB was measured from two spectra taken within $20\,{\rm min}$ ($-77.62\pm0.60\,{\rm km\,s^{-1}}$ and $-78.39\pm0.62\,{\rm km\,s^{-1}}$) by \citet{copperwheat11}. The brighter F6-8V-type MS companion PG\,1618+563A has an RV measured by Gaia ($-76.90\pm1.87\,{\rm km\,s^{-1}}$). The pair is separated by $a=2697\pm96\,{\rm au}$. Since there is no IR excess or any spectroscopic features of a cool companion visible in the spectrum and no significant RV variation between the components detected, we conclude that PG\,1618+563 is a wide binary.

PG\,1411+590 was classified as sdB by \citet{green86} and we confirmed the CPM object with $\Delta \theta=1.91356\pm0.00012\,{\rm arcsec}$ found by \citet{pelisoli20} based on the revised astrometry. We performed a spectroscopic and SED analysis resulting in a rather high surface gravity and low luminosity for the given temperature with respect to other sdBs placing the star below the EHB in both the Kiel (see Fig.~\ref{tefflogg}) and the HR-diagram. It also has the very low He abundance characteristic for many stars of this class, which are thought to originate from intermediate progenitors \citep{dawson26a,latour26}. The mass of $0.44\pm0.07\,M_{\rm \odot}$ is also consistent with this scenario within the uncertainties, because it predicts masses smaller than canonical. Based on 6 epochs of spectroscopy we conclude that the sdB (PG\,1411+590A) is not RV-variable ($\log{p}=-0.09$). We also do not detect any variability in the ZTF and ATLAS light curves. The SED analysis of the cool companion (PG\,1411+590B) is consistent with a MS star of K5-6V type. We conclude that PG\,1411+590 is a wide binary separated by $a=3017\pm196\,{\rm au}$. 

\begin{table}
\caption{\label{tab:wide} Confirmed sdO/Bs in wide binaries.}
\begin{center}
\begin{tabular}{llll}
\hline
\noalign{\smallskip}
Name                         &   type             & $a$                \\
                             &                    &  [au]               \\
\noalign{\smallskip}                                                    
\hline                                                                  
\noalign{\smallskip}
CPD$-$73\,420                &    sdB+G6-K2       & $537\pm5$           \\ 
GALEX\,J063952.0+515658      &    sdB+G6-K2       & $2306\pm25$         \\
PG\,1618+563                 &    sdB+F6-8        & $2697\pm96$         \\
PG\,1411+590                 &    sdB+K5-6        & $3017\pm196$        \\
GALEX\,J172125.7+090311      &    sdB+K0-3        & $8626\pm555$        \\
KIC\,6188286                 &    sdB+M4          & $10103\pm169$       \\
UCAC4\,190$-$121347          &    sdB+M2          & $17403\pm188$       \\
Feige\,91                    &    sdB+M3          & $18645\pm243$       \\
PG\,1604+504                 &    sdB+G0-7        & $40881\pm614$       \\
\noalign{\smallskip}
\hline\hline
\end{tabular}
\end{center}
\end{table}

GALEX\,J172125.7+090311 has been recognized as hot subdwarf by \citet{perez16} and LAMOST spectra have been analysed by \citet{lei18,luo19,luo21}. \citet{he25b} measured a non-significant RV shift of $29\pm10\,{\rm km\,s^{-1}}$. The atmospheric parameters are consistent with an sdB star. The single-star SED fits well to the spectroscopic parameters, although the derived mass is unusually high ($0.7\pm0.1\,M_{\rm \odot}$). Based on 3 epochs we confirm that the star is not RV-variable. It also shows no LC variability in ATLAS. The SED parameters of the CPM companion with $\Delta \theta=4.86325\pm0.00006\,{\rm arcsec}$ detected by \citet{pelisoli20} and confirmed here are consistent with an K0-3V type star. We conclude that GALEX\,J172125.7+090311A is an sdB in a wide binary system with a  companion (GALEX\,J172125.7+090311B) separated by $a=8626\pm555\,{\rm au}$.

KIC\,6188286 was first mentioned as sdB in \citet{oestensen10} and found to be non-variabel in Kepler photometry. The authors also performed a spectroscopic analysis consistent with a single sdB star. We determine consistent atmospheric parameters using the same WHT/ISIS spectrum ($R=1600$, $3100-5300\,{\rm \AA}$) as \citet{oestensen10} and a typical mass.  A fit of an archival LAMOST spectrum yields consistent parameters and an RV of $64.3\pm1.4\,{\rm km\,s^{-1}}$, which matches the RV obtained from the ISIS spectrum ($62.0\pm1.8\,{\rm km\,s^{-1}}$) excluding an inner binary. The distant ($15.91088\pm0.00019\,{\rm arcsec}$) CPM companion detected by \citet{pelisoli20} is again confirmed by Gaia DR3. The companion is quite faint and the SED consistent with an M4V type star. We therefore consider KIC\,6188286 as wide binary system with sdB primary (KIC\,6188286A) and MS companion (KIC\,6188286B) in a wide orbit of $a=10103\pm169\,{\rm au}$. 

UCAC4\,190$-$121347 has been discovered to be an sdB and analysed by \citep{dawson24,dawson26a}, who found typical atmospheric parameters and mass. Based on spectra taken at two epochs, \citet{dawson26b} measured no significant RV shift. We discovered a CPM companion at $\Delta \theta=42.32118\pm0.00008\,{\rm arcsec}$ using Gaia DR3. The SED parameters are consistent with an M2V type star. The lack of RV and LC variability as well as a composite companion point towards a single sdB (UCAC4\,190$-$121347A) in a wide binary with a companion (UCAC4\,190$-$121347B) separated by $a=17403\pm188\,{\rm au}$.

Feige\,91 has been identified as sdB very early by \citet{feige58} and a CPM companion has been detected by \citet{pelisoli20}. Being close-by and part of the 500\,pc sample, the star has been analysed in detail by \citet{dawson26a} resulting in typical parameters. \citet{dawson26b} did not detect significant RV variations ($\log{p}=0.11$) and could exclude a close inner binary. We confirmed the astrometric association of the quite far-out CPM component ($\Delta \theta=39.78709\pm0.00010\,{\rm arcsec}$) with Gaia DR3. The SED of this object (Feige\,91B) is consistent with an M3V type star. In conclusion, we consider Feige\,91B to be the wide companion of the sdB Feige\,91A at a separation of $a=18645\pm243\,{\rm au}$.

PG\,1604+504 was reported as sdB by \citet{green86} and the spectrum was analysed by \citet{dawson26a,latour26}. We discovered a CPM companion separated by $\Delta \theta=99.62319\pm0.00005\,{\rm arcsec}$ (see Fig.~\ref{charts}, right panel), which not only matches astrometrically, but also in terms of RV. Gaia DR3 measures an RV of $-64.10\pm1.47\,{\rm km\,s^{-1}}$ for the companion, which matches the RV of the sdB ($-55.5\pm11.1\,{\rm km\,s^{-1}}$) determined by \citet{dawson26b}. In addition, the RV of the sdB does not change significantly with time. The SED parameters of the cool companion are consistent with a G0-7V star (see Fig.~\ref{seds_candidates}). We therefore conclude that the system is a ultra-wide binary with a separation of $a=40881\pm614\,{\rm au}$.

\begin{figure*}
\begin{center}
\includegraphics[width=11cm]{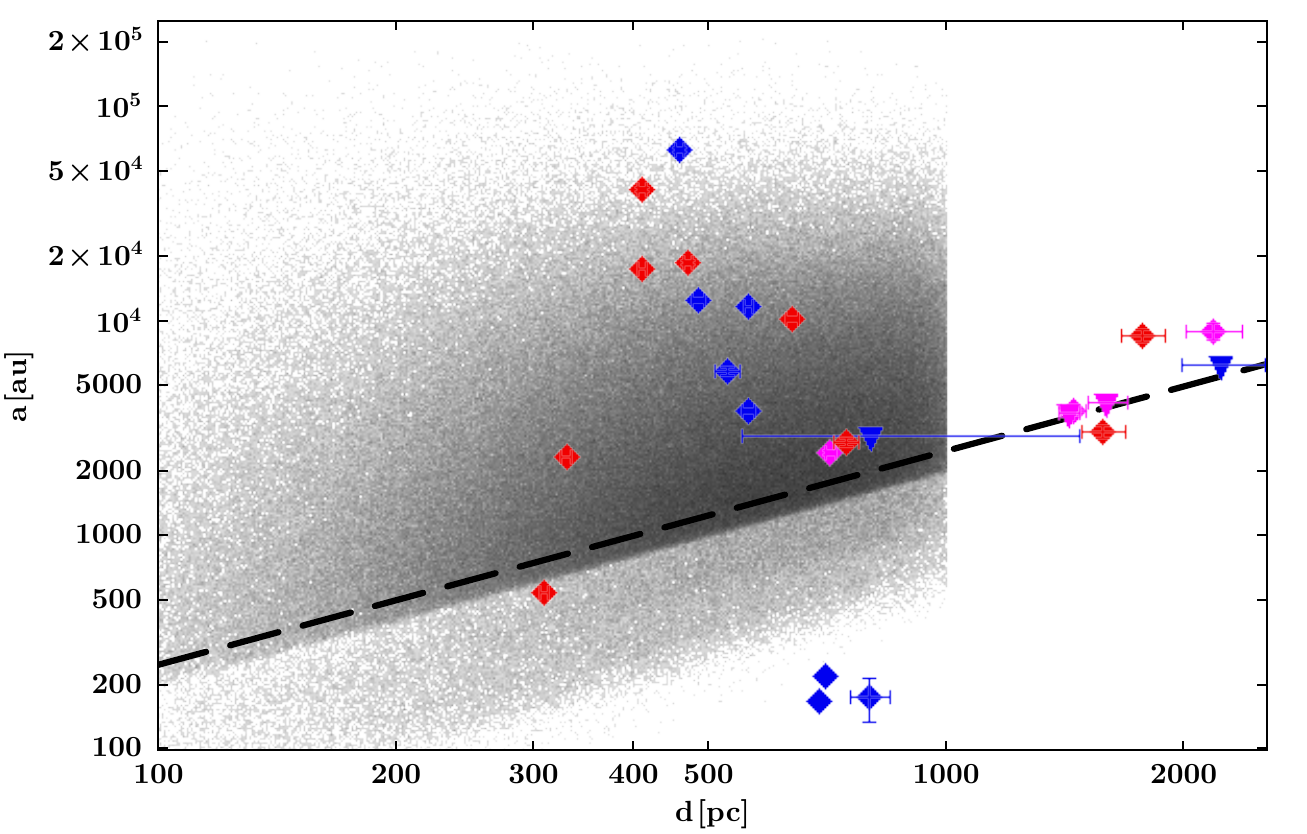}
\includegraphics[width=7cm]{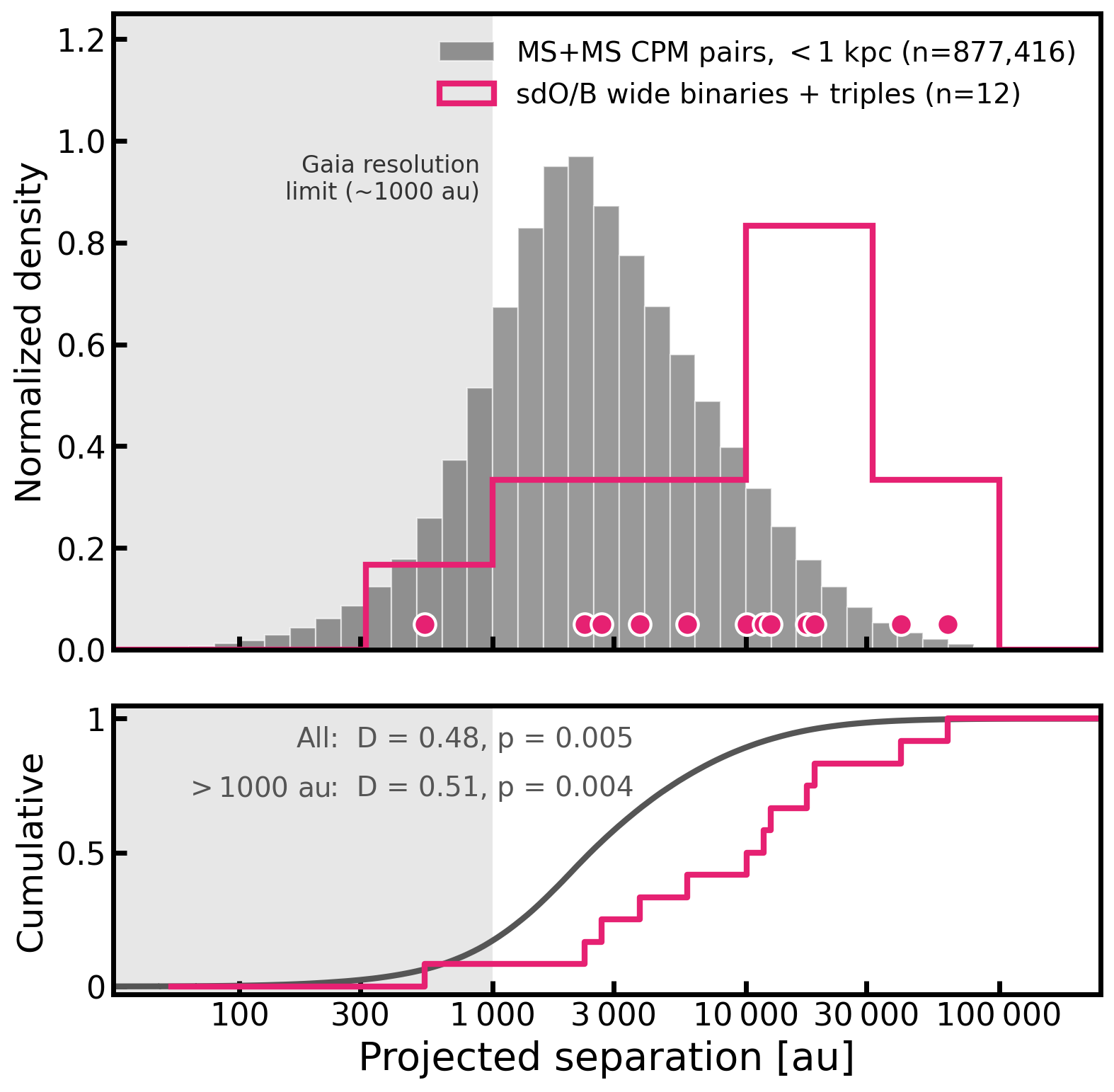}
\caption{Left panel: The distance is plotted in logarithmic scale against the separation, either the one of the binary or the one of the outer tertiary in the case of triples. Upper limits in separation are marked with downward triangles, the rest with diamonds. Blue symbols mark confirmed triples, purple symbols triple candidates and red symbols confirmed binaries. Overplotted in grey is the sample of high confidence MS+MS CPM pairs from \citet{elbadry21}. The dashed line marks the threshold for resolving sdO/Bs in wide binaries. Upper right panel: The purple histogram marks the normalized density distribution of the confirmed triples and wide binaries with distances $\leq1\,{\rm kpc}$ and well measured separations (marked as purple circles). The high confidence MS+MS CPM pairs from \citet{elbadry21} are marked as grey filled histogram. The shaded area in light grey marks separations not resolvable by Gaia. Lower right panel: Cumulative distribution of the two samples using the same colour coding.}
\label{triple_sample}
\end{center}
\end{figure*}

\begin{figure}
\begin{center}
\includegraphics[width=9cm]{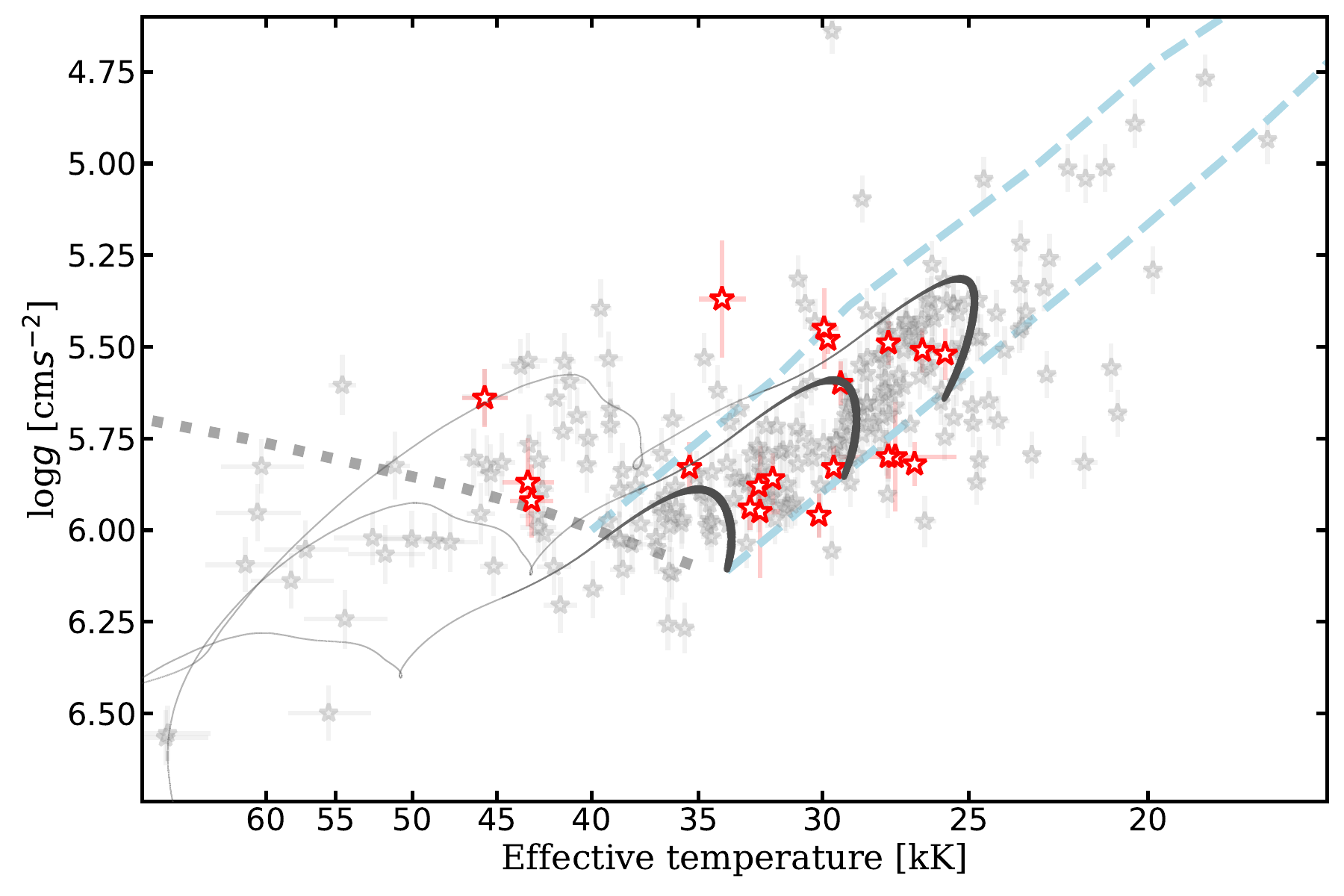}
\includegraphics[width=9cm]{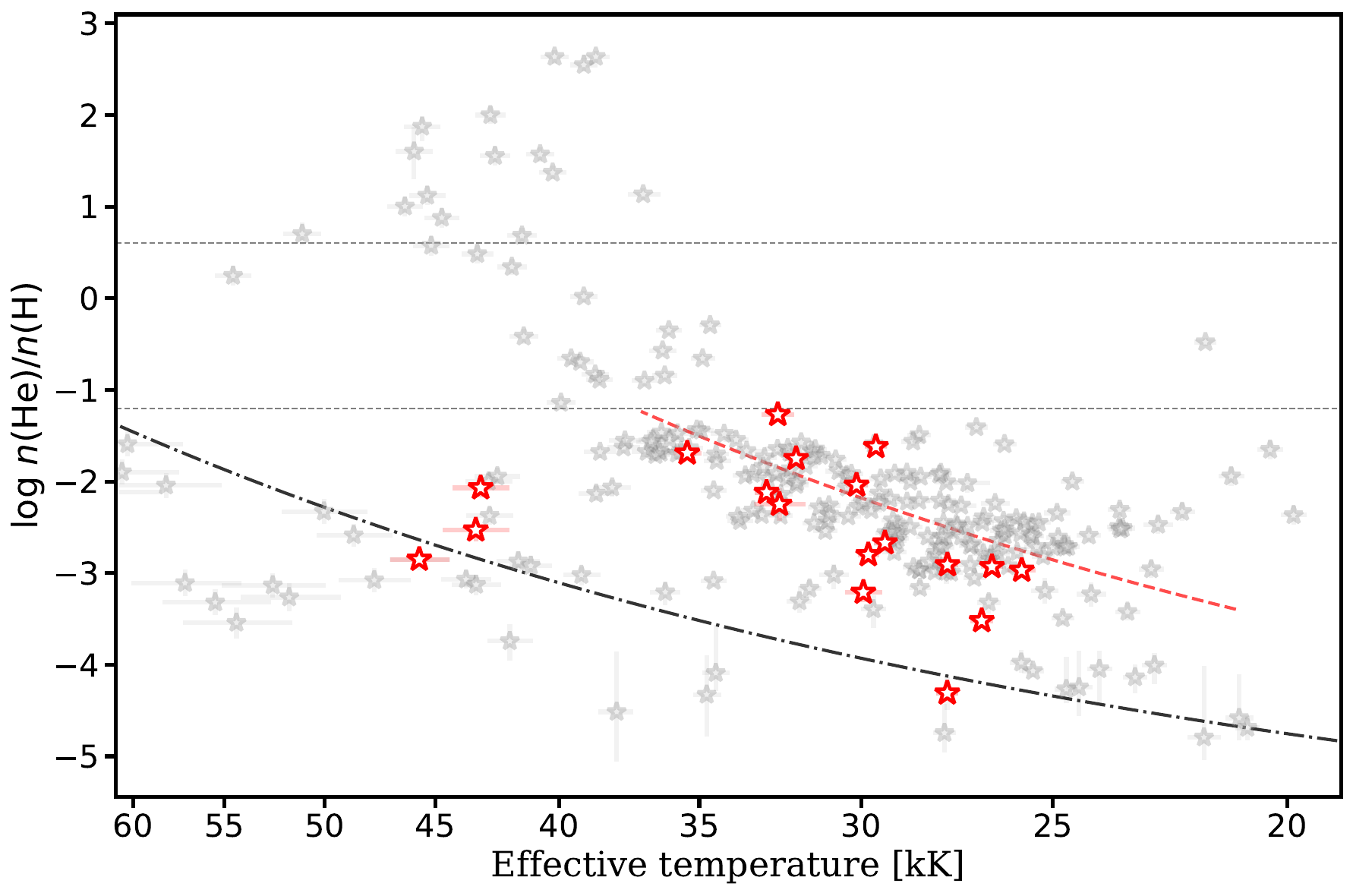}
\caption{Upper panel: $T_{\rm eff}-\log{g}$ diagram of the sdO/Bs in our sample (red) and the single-lined sdO/Bs from the 500\,pc sample (grey) of \citet{dawson26a} for comparison. Three solar-metallicity EHB evolutionary tracks for a core mass of $0.45\,M_{\rm \odot}$ and three different hydrogen envelope masses from \citet{han03} are given as solid-black lines: 0.00, 0.001, and $0.005\,M_{\rm \odot}$ from bottom to top. The thickness of the lines is linearly proportional to the predicted evolutionary time. The EHB is indicated by dashed blue lines \citep{dorman93} and the helium-MS \citep{paczynski71} as a dotted-grey line. Lower panel: Helium abundance-$T_{\rm eff}$ diagram for the same stars. The helium sequences identified by \citet{edelmann03,nemeth12} are marked.}
\label{tefflogg}
\end{center}
\end{figure}

\begin{figure}
\begin{center}
\includegraphics[width=8cm]{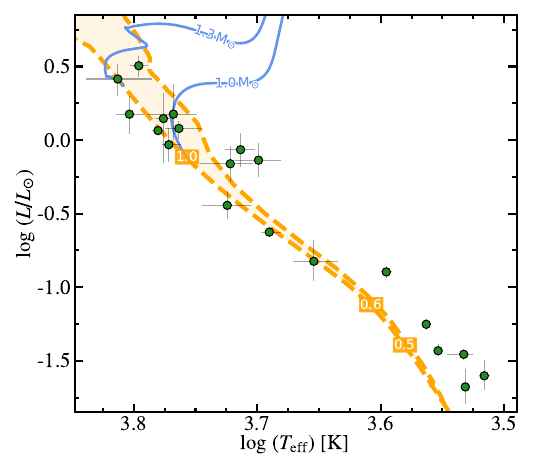}
\caption{Hertzsprung-Russell diagram of the cool resolved companions. 
%Green circles mark the stars with parameters determined with our SED tool, blue diamonds the ones with parameters from Gaia. -> now all of them have SEDs
The lower dashed orange line indicates the zero-age MS for solar metallicity with masses annotated. The upper dashed line marks the  position when either central H burning ends (terminal age MS) or when the stellar age exceeds the age of the Universe.
%, the MS is shaded in orange. 
Two associated evolutionary tracks for different masses are marked by blue lines \citep{hidalgo18}.}
\label{hrdcomp}
\end{center}
\end{figure}

\section{Wide-binary and triple properties of sdO/Bs}\label{properties}

In total, we identified 10 triple systems and 9 wide binaries. Nine systems qualify as triple or wide binary candidates. Fig.~\ref{triple_sample} shows the separation of either the binary or the outer tertiary in the case of hierarchical triples as a function of distance. The dashed line marks the detection limit of Gaia DR3 resulting from the angular resolution limit of $2.5\,{\rm arcsec}$ \citep{elbadry24}. For the sdO/Bs closest to us at $\sim200\,{\rm pc}$ \citep{dawson24}, we should be able to resolve companions down to $\sim500\,{\rm au}$. This upper limit increases to $\geq5000\,{\rm au}$ at a distance of $2\,{\rm kpc}$, which is also close to the current limiting distance for reliable parallaxes. The three triples with much smaller separations have been resolved by HST. Overall, the separations of the triples span a very wide range ($\sim200-60000\,{\rm au}$) as do the binaries, which are exclusively found by Gaia ($\sim500-40000\,{\rm au}$). This range in separations is similar to the one of the high confidence ($\Re \leq0.1$) visual MS+MS binaries detected by \citet{elbadry21} up to a distance of $1\,{\rm kpc}$, which are shown for comparison. 

However, the relative fraction of ultra-wide binaries and triples among the sdO/Bs is much higher than the one of the MS+MS binaries. The distribution of the Gaia sample of \citet{elbadry21} shown in Fig.~\ref{triple_sample} illustrates that CPM pairs with separations of $<4000\,{\rm au}$ should be much more abundant than pairs exceeding $\sim10000\,{\rm au}$. We performed a two sample Kolmogorov-Smirnov test to derive the probability that the high confidence MS+MS CPM pair sample of \citet{elbadry21} and our sample have the same underlying separation distribution. To minimize selection biases we restricted our comparison sample to the 12 confirmed triple and wide binary systems based on Gaia data with separations of less than $1\,{\rm kpc}$, which is also the distance limit of the MS+MS sample of 877416 CPM pairs. The resulting p-value is 0.005. Repeating the same calculation, but removing pairs with separations $<1000\,{\rm au}$ not securely resolvable by Gaia results in an even smaller $p=0.004$. This is also the range of separations, where our sample should be reasonably complete at least up to $500\,{\rm pc}$ encompassing 8 out of 12 of the CPM pairs (see Sect.~\ref{fractions}). The apparent difference in separation distribution of both samples is therefore also statistically highly significant, although the incompleteness of both samples is not fully quantifiable. 

The far out companions are MS stars with a wide range of spectral types ranging from M3V to F6V. Most of the companions are consistent with solar metallicities (see Fig.~\ref{hrdcomp}).\footnote{The coolest companions do not match the main sequence, but are situated above. We speculate that the SED temperatures might be somewhat underestimated, because new atmospheric models for M-stars \citep{hauschildt25} show systematic deviations with respect to the models we used.} A significant fraction of the wide companions are MS stars of late K and M type, which due to their faintness would not be detectable based on IR-excesses in their spectral energy distributions (SEDs) if unresolved by Gaia. Such binaries located as larger distances would then be misclassified as single stars.

\section{Wide-binary and triple fractions}\label{fractions}

Determining the fraction of sdO/B stars in wide binaries or triples is not straightforward. \citet{pelisoli20} found 16 candidate CPM pairs out of 2938 sdO/Bs in Gaia DR2 and estimated a very small fraction of $\sim0.5\%$. The underlying sample of known sdO/Bs, however, was drawn from the literature and inhomogeneously selected. Furthermore, selection effects caused by limitations in the ability of Gaia to resolve and detect close-by stars were not taken into account. Those are now better characterised in Gaia DR3.

To determine more realistic fractions, we will use the volume-complete 500\,pc sample of 305 well characterised sdO/Bs and correct for those selection effects. We followed the target selection approach of \citet{dawson24} taking into account the statistical parallax uncertainty and the zero point correction and found 3 triple systems and 5 wide binaries in this volume. This corresponds to a triple fraction of $1.0\pm0.6\%$ and a binary fraction of $1.6\pm0.7\%$. Here and in the rest of the section we adopt binomial $1\sigma$ standard errors for all the fractions. 

Now we estimate the fraction of companions, we might have missed, because they are too faint. Since we detected stars as late as M3V type, where the latest-type companion is still three magnitudes brighter than the detection limit of Gaia, we assume that the sample is complete down to about M5V. We make the very conservative  assumption that the distributions of masses and spectral types of the companions follow the local initial mass function (IMF). About $85\%$ of the stars in the volume-complete 20\,pc sample of the solar neighbourhood by \citet{kirkpatrick24} are of spectral types earlier than M5V. Because the angular separation down to which resolved sources can be detected is a strong function of the brightness contrast \citep{elbadry24}, this only holds for faint sources separated by $>10\,{\rm arcsec}$ or $>2000-4000\,{\rm au}$, while for brighter companions the detectable separations are $>500-1000\,{\rm au}$. All but one of the systems within 500\,pc have separations $>2000\,{\rm au}$ and the closer system CPD$-$73\,420 has a bright G-type companion. The corrected triple fraction of $1.2\pm0.6\%$ and binary fraction of $1.9\pm0.8\%$, are therefore only marginally higher than the uncorrected ones. In addition, the true correction is likely even smaller, because observational studies of binaries indicate significantly fewer companions at the low-mass end than predicted by the IMF \citep[e.g.][]{moe17}.

To estimate the fraction of non-detections due to the limited resolving power of Gaia, we assume that all systems wider than $\sim1000\,{\rm au}$ would be detected. However, in the nearly complete sample of solar-type binary stars within 25\,pc analysed by \citet{raghavan10} only $11.5\%$ of the binaries have separations exceeding $1000\,{\rm au}$. If we would assume a similar distribution of separations for our sample, the corrected fractions for triples and binaries would rise to $10\pm2\%$ and $17\pm2\%$, respectively.

This, however, is likely not correct, because the separation distribution of the sdO/Bs appears to be wider than for the MS stars (see Sect.~\ref{properties}). In Sect.~\ref{discussion} and Sect.~\ref{massloss} we discuss a potential scenario related to mass-loss during the formation of the sdO/Bs, which could lead to a widening of the orbits by factors of $\sim1.4-4.0$. As a consequence the detection limit of $\sim1000\,{\rm au}$ for wide companions to sdO/Bs would correspond to limiting separations of $\sim250-710\,{\rm au}$ for the MS star progenitors. A fraction of $\sim26-36\%$ of the binaries in the solar neighbourhood have separations in this range \citep{raghavan10} leading to smaller corrections to the sdO/B wide binary and triple fractions. Furthermore, the MS stars close-by are not really representing the sdO/B progenitors, which have been older MS stars with lower metallicities and potentially also different binary properties \citep[e.g.,][]{moe19}. In conclusion, we can only derive upper limits for the corrected triple and wide binary fractions of sdO/Bs of $<12$ and $<19\%$, respectively.

This still means that most of the wide, non-interacting sdO/B binaries and hierarchical triples should have separations between a few au and $1000\,{\rm au}$. The sample of \citet{heber02} consists of 19 exclusively composite sdBs inhomogeneously selected from the literature and contains three triples ($16\pm8\%$) with $a_{\rm out}\sim200\,{\rm au}$ consistent with the fractions derived from the Gaia sample. Preliminary numbers from an ongoing RV follow-up of composite sdB binaries conducted by Molina et al. (in prep.) also provide hints about the fraction of unresolved wide binaries. The authors found two out of 18 stars ($11\pm7\%$) to show no RV variations indicative of wide non-interacting binaries instead of post-RLOF systems. 

All those fractions are similar to the respective fractions of the solar-type MS stars, which have observed triple fractions of $14\pm2\%$ and wide binary fractions of $19\pm2\%$ \citep{tokovinin14}. 

\section{Post-merger candidates with cool companions}\label{post-merger}

Triple evolution can lead to the formation of binary and even single stars. Given the strong evidence for merger formation in the case of the He-enriched sdO/Bs, such stars found in composite binaries with FGK-type stars would also be candidates for previous triple evolution. We divide the He-sdO/Bs based on their helium abundance as introduced in \citet{dawson26a,latour26} into intermediate helium-rich iHe-sdO/Bs ($-1.2<\log{n_{\rm He}/n_{\rm H}}<0.6$) and extreme helium-rich eHe-sdO/Bs ($\log{n_{\rm He}/n_{\rm H}}>0.6$). The most detailed study has been performed for the iHe-sdOB+F binary EC\,22536$-$5304, which also shows extreme enrichment of heavy elements \citep{dorsch21,dorsch26}. However, in this case the short tentative orbital period of $\sim450\,{\rm d}$ indicates stable RLOF as formation scenario for the hot subdwarf and the abundance pattern an alternative enrichment process via a delayed helium flash and not a merger.

We searched for composite systems among He-sdO/Bs and performed a detailed SED analysis \citep{heber18} of the $\sim13000$ sdO/B candidates with reliable parallaxes from \citet{culpan22}. A crossmatch with the catalogue of spectroscopically identified sdO/Bs \citep{culpan22} and the SALT survey of helium-rich subdwarfs \citep[][Dorsch et al. in prep.]{jeffery26} resulted in 33 objects. The individual objects are listed in Table~\ref{tab:merger}. 18 of those stars are also in the catalogue of \citet{viscasillas24}, who used Gaia data and artificial intelligence techniques to identify composite binary sdO/Bs. However, only 11 binaries are detected, while 7 with mostly later-type companions are not. The main reason is likely the limited wavelength coverage of the Gaia data. \citet{li26} performed a similar study using Gaia DR3 in combination with spectroscopy from the Sloan Digital Sky Survey and detected all 7 objects overlapping with our sample correctly as binaries. 

BPS\,CS\,22956$-$0094 has been studied by \citet{snowdon25}, who detected a weak photometric variation with a period of $0.388\,{\rm d}$, but no significant RV variations making a binary origin of the light curve variation unlikely. \citet{scott23} analysed EC\,21098$-$1848 concluding that the observed IR-excess is unlikely to originate from a stellar companion, while our analysis is consistent with a regular K-type MS companion. 

There are also two peculiar sdBs known \citep[EC\,22081$-$1916, SB\,290][]{geier11,geier13a}, which have been proposed to be single stars formed by merger events, because of their high rotational velocities in contrast to the vast majority of the slowly rotating sdBs. We have detected IR excesses in their SEDs caused by K-type companions in both cases (see Fig.~\ref{seds_candidates}). Furthermore, high rotational velocities of the sdB primaries are neither observed in the known composite sdB+FGK binaries nor expected, because the stripping of the progenitor would lead to a loss of angular momentum. Furthermore, \citet{geier13a} reported an RV shift of $\sim25\,{\rm km\,s^{-1}}$ over a timebase of $16\,{\rm yr}$ for SB\,290, which might be caused by the wide companion. 

Mergers in triple systems or even triggered by the far-out tertiaries as proposed by \citet{clausen11,preece22} might be possible formation scenarios for all those objects. The most recent catalogue of spectroscopically classified sdO/Bs \citep[][updated by Geier priv. comm.]{culpan22} contains 875 He-sdO/Bs and another 430 sdOs, a classification often also used for He-rich objects in the older literature. We estimate that the full sample we checked for IR excesses contains $\sim1000$ He-sdO/Bs, of which only 33 showed such an excess. This fraction of $\sim3\%$ is an order of magnitude smaller than the corresponding fraction of one third sdB+MS systems among the sdB population \citep{dawson24}. This might be an indication of a formation scenario different from stable RLOF. However, the selection function of this sample is not well defined and a formation similar to EC\,22536$-$5304 cannot be excluded yet.  

\section{Discussion and conclusions}\label{discussion}

Although we only found very few individual sdO/Bs in wide binaries and triple systems, our careful correction for selection effects revealed that the underlying fractions are consistent with the ones of solar-type star, which are regarded to be the main progenitors of sdO/Bs. The shortage of CPM pairs to sdO/Bs proposed in the study of \citet{pelisoli20} was caused by selection biases. The most important one is the limited ability of Gaia to resolve close-by sources. This result underlines the importance of unbiased, volume-complete samples \citep{raghavan10,dawson24} to determine fundamental properties of stellar populations. The match between the triple fractions provides further evidence for the evolutionary connection between low-mass stars and sdO/Bs, because a high fraction of intermediate-mass progenitors would result in a higher triple fraction \citep{tokovinin14}. 

We also found some hints that the presence of tertiaries might have an impact on sdO/B formation. However, it is still unclear whether tertiaries influence merger scenarios. That the only two fast rotating sdBs, which have not been spun up by tidal interactions in close binaries, have wide companions might point in this direction, but not with statistical significance yet. Whether this is also the case for the He-sdO/Bs is still unclear and requires the relative fractions and properties of those systems to be studied in more detail. 

Another important result of our study is the higher fraction of sdO/Bs in very wide orbits with respect to the progenitor population. Since sdBs are stripped, evolved stars, they lost mass during their evolution. How much, depends on the mass-loss mechanism and the mass of the progenitor (see Sect.~\ref{massloss} for details). After the primary evolved via single star evolution, the separation of a binary, which initially consisted of two solar-type stars, would only widen by a factor of $w\sim1.3$. The mass lost in the formation process of sdO/Bs and the associated widening of the outer orbits depends on the scenario. Small to moderate amounts of mass are lost via RLOF and the CE ejection of low-mass stars leading to $w\sim1.4-2.0$, whereas CE ejections of intermediate mass stars or mergers of He-WDs are accompanied by much higher mass loss leading to more significant widenings or even dynamical disruptions. This enhanced mass-loss might explain the wider separations seen with respect to the MS+MS binaries. Dynamical disruptions can only reduce the number of wide systems, but not produce an excess. 

The separation distribution in a larger sample of sdO/B-CPM systems drawn from Gaia DR4 might put constraints on the formation channels of sdO/Bs, because of the very different amounts of mass-loss predicted for the diverse scenarios. Detailed studies based on high-quality spectra of the earlier-type G/F-type CPM partners will allow to us determine their metallicities, ages, and population memberships, as well as to pinpoint the in general weakly constrained masses of the sdB progenitors by fitting evolutionary tracks. Gravitational redshift differences can be used to put constraints on the masses and radii of the sdBs in a similar way as described in \citet{raddi25}, well suited to test alternative methods for mass determination using parallaxes and SEDs, close eclipsing binaries or asteroseismology. Future releases of Gaia data will not only reveal more sdO/Bs in triple and wide binary systems, but also put constraints on the yet unknown orbital parameters of the post-merger candidates. 

\begin{acknowledgements}

MP and FM were supported by the Deutsche Forschungsgemeinschaft (DFG) through grant GE2506/18-1. HD was supported by the DFG through grant GE2506/9-2. MD is supported by the Deutsches Zentrum für Luft- und Raumfahrt (DLR) through grant 50-OR-2510. We would like to thank Ayesha Arshad Arain for her contribution to the SED analysis during her master thesis project at the University of Potsdam. We thank Roy \O stensen for sharing his data. More acknowledgments can be found in Sect.~\ref{acknowl}.

\end{acknowledgements}

\bibliographystyle{aa}
\footnotesize
\bibliography{references.bib}

\clearpage

\begin{appendix}

\section{Acknowledgments}\label{acknowl}

This project has received funding from the European Union’s Horizon 2020 research and innovation programme under grant agreement No 101004719 (ORP: OPTICON RadioNet Pilot). Based on observations made with the Nordic Optical Telescope, owned in collaboration by the University of Turku and Aarhus University, and operated jointly by Aarhus University, the University of Turku and the University of Oslo, representing Denmark, Finland and Norway, the University of Iceland and Stockholm University at the Observatorio del Roque de los Muchachos, La Palma, Spain, of the Instituto de Astrofisica de Canarias. The NOT data were obtained under program OPTICON 24B017.

Some of the data presented here were obtained with ALFOSC, which is provided by the Instituto de Astrofisica de Andalucia (IAA) under a joint agreement with the University of Copenhagen and NOT.
Guoshoujing Telescope (the Large Sky Area Multi-Object Fiber Spectroscopic Telescope LAMOST) is a National Major Scientific Project built by the Chinese Academy of Sciences. Funding for the project has been provided by the National Development and Reform Commission. LAMOST is operated and managed by the National Astronomical Observatories, Chinese Academy of Sciences. 

SDSS-IV acknowledges support and resources from the Center for High Performance Computing at the University of Utah. The SDSS website is www.sdss4.org. SDSS-IV is managed by the Astrophysical Research Consortium for the Participating Institutions of the SDSS Collaboration including the Brazilian Participation Group, the Carnegie Institution for Science, Carnegie Mellon University, Center for Astrophysics | Harvard \& Smithsonian, the Chilean Participation Group, the French Participation Group, Instituto de Astrofísica de Canarias, The Johns Hopkins University, Kavli Institute for the Physics and Mathematics of the Universe (IPMU)/University of Tokyo, the Korean Participation Group, Lawrence Berkeley National Laboratory, Leibniz Institut für Astrophysik Potsdam (AIP), Max-Planck-Institut für Astronomie (MPIA Heidelberg), Max-Planck-Institut für Astrophysik (MPA Garching), Max-Planck-Institut für Extraterrestrische Physik (MPE), National
Astronomical Observatories of China, New Mexico State University, New York University, University of Notre Dame, Observatário Nacional/MCTI, The Ohio State University, Pennsylvania State University, Shanghai Astronomical Observatory, United Kingdom Participation Group, Universidad Nacional Autónoma de México, University of Arizona, University of Colorado Boulder, University of Oxford, University of Portsmouth, University of Utah, University of Virginia, University of Washington, University of Wisconsin, Vanderbilt University, and Yale University.

The Digitized Sky Survey was produced at the Space Telescope Science Institute under U.S. Government grant NAG W-2166. The images of these surveys are based on photographic data obtained using the Oschin Schmidt Telescope on Palomar Mountain and the UK Schmidt Telescope. The plates were processed into the present compressed digital form with the permission of these institutions. 

\newpage

\section{Candidate triple systems}\label{candidates}

EC\,20228$-$3628 is an sdB+F composite binary showing a high RV-variability of $\Delta RV=51\pm5\,{\rm km\,s^{-1}}$ \citep{copperwheat11}. There is not enough photometry for this source to perform a reliable SED analysis and it is not variable in TESS. The upper limit for the separation of the companion is $<3700\,{\rm au}$.

GALEX\,J073712.2+264225 is listed as sdB+G0V by \citet{lei23} and a significant RV shift with $\Delta RV_{\rm max}=56\pm13\,{\rm km\,s^{-1}}$ is reported by \citet{he25b}. There is no resolved source close-by. We only detected a weak IR excess more consistent with an late K7-type star and a maximum RV shift of $\sim100\,\,{\rm km\,s^{-1}}$ based on 14 individual epochs, which would still be consistent with a close sdB+K binary, but is also not highly significant ($\log{p}=-2.5$). The TESS and ATLAS light curves show no variability due to a reflection effect or eclipses characteristic for such binaries. We therefore conclude that the cool companion is likely not causing the RV-variability and consider this system as candidate for a triple with a upper separation limit of $<4200\,{\rm au}$.

KPD\,2254+5444 was reported as hot subdwarf by \citet{downes86} and we performed the first classification as sdO and spectroscopic analysis of this star. We confirm the astrometric association of a faint and red object with $\Delta \theta=3.41732\pm0.00007\,{\rm arcsec}$ reported by \citet{pelisoli20}. The SED is consistent with a K8-9V star. No variability was detected in ZTF and ATLAS (the TESS light curve is highly contaminated). Since we cannot exclude an inner binary, we conclude that KPD\,2254+5444 is still a candidate post-CE triple system with sdO/B primary and a  companion separated by $a_{\rm out}=2426\pm35\,{\rm au}$.

PG\,1623+386 has been identified as hot subdwarf by \citet{green86} and spectroscopic analyses have been performed by \citet{saffer94,luo19,luo21}. Fitting a reduced, low-resolution ($\sim6\,{\rm \AA}$) spectrum obtained with the Boller \& Chivens Cassegrain spectrograph mounted at the 2.3\,m telescope at Steward Observatory also used by \citet{saffer94} we confirm previous analyses revealing the star to be a hot hydrogen-rich sdO. Since both low S/N and especially low resolution can lead to systematic RV shifts, we refrain from making a conclusion about the RV variability of the sdO here. \citet{green86,saffer94} reported the star as visual double. The physical association of the pair was later confirmed by \citet{pelisoli20} and our own analysis. The SED parameters of the cool companion, which is separated by $\Delta \theta=4.14916\pm0.00010\,{\rm arcsec}$, are consistent with an MS star of G6-0V type. The TESS light curve shows a periodic signal ($P\sim3.52\,{\rm d}$) at the level of a few percent, which might be due to rotational modulation of the companion caused by spots. However, given that only half of the flux in the TESS aperture comes from the companion, the corrected amplitude would be quite high \citep[see][for other examples]{pelisoli20}. We regard PG\,1623+386 as a candidate triple system with an sdO (PG\,1623+386AB) component and a wide G6-0V companion (PG\,1623+386C, $a_{\rm out}=9018\pm751\,{\rm au}$).

PG\,1629+081 was reported by \citet{heber02,barlow14,he25b} and is also identified as CPM pair in the catalogue of \citet{elbadry21}. While the proper motion deviations would fulfill our criteria, the parallax mismatch is too high. However, we did neither inflate the parallax uncertainty as suggested by \citet{elbadry21} nor apply a zero-point correction and therefore classify this object as a candidate triple system to be checked again with data from Gaia DR4.

GD\,319 is a close sdB binary \citep{maxted00b} and was proposed as a triple candidate by \citet{farihi05}. The far-out object ($r\sim125\,{\rm arcsec}$) turns out not to form a CPM pair with the sdB binary. A close-by ($r\sim2.5\,{\rm arcsec}$) resolved K-star was reported as not physically associated by \citet{farihi05}, but is included in the CPM pair catalogue of \citet{elbadry21}. We checked the astrometry in Gaia DR3 and detected a significant deviation of the two components in $\mu_{\rm \delta}$. \citet{elbadry21} overestimated the maximum angular separation variation due to Keplerian motion, because they use a default total mass for all binaries of $5\,M_{\rm \odot}$, whereas the total mass of GD\,319 is only $\sim1.4\,M_{\rm \odot}$. Furthermore, the RV of the cool resolved object measured by Gaia is $6.68\pm1.37\,{\rm km\,s^{-1}}$. We have refined the orbital solution combining new spectra of GD\,319 from the 500\,pc sample project with archival data ($P=0.6027521(8)\,{\rm d}$, $K=28.0\pm2.0\,{\rm km\,s^{-1}}$, $\gamma=12.7\pm1.5\,{\rm km\,s^{-1}}$, see \citet{dawson26b} for details). Corrected for the gravitational redshift of the sdB, the systemic velocity is $10.5\pm1.7\,{\rm km\,s^{-1}}$, which agrees within $2-3\sigma$ with the RV of the companion. We therefore regard GD\,319 as a strong candidate for a triple system to be checked again in Gaia DR4.

\begin{figure*}
\includegraphics[width=6cm]{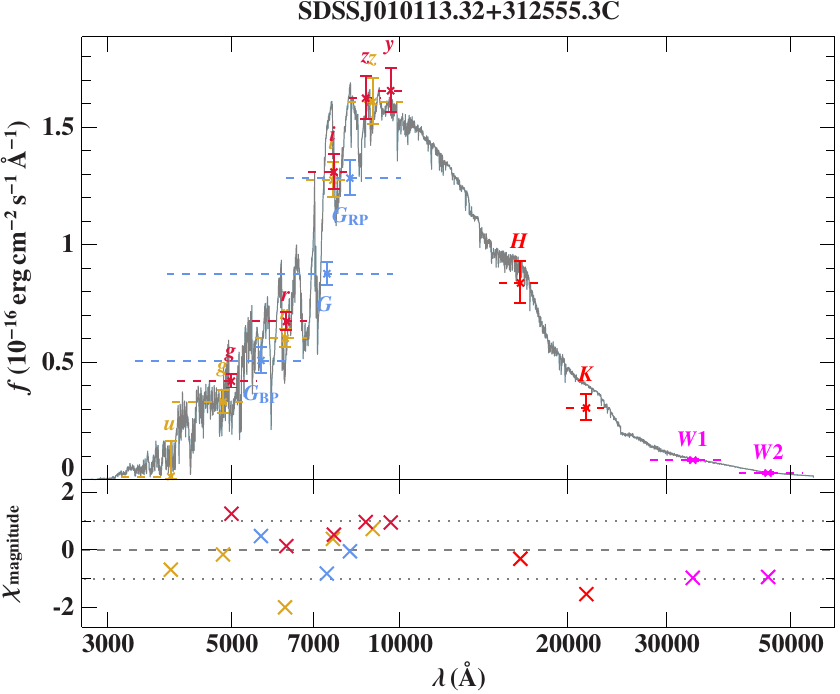}
\includegraphics[width=6cm]{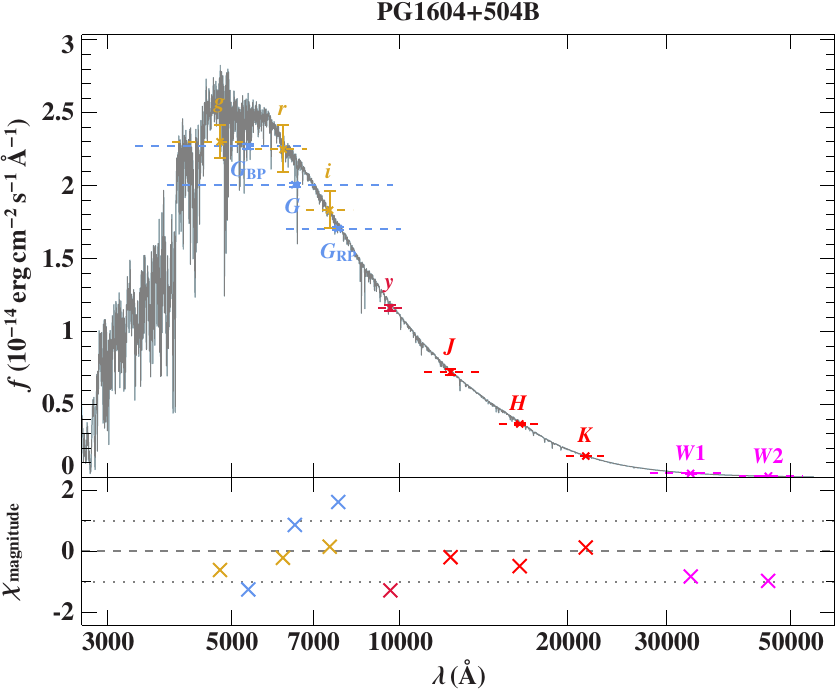}
\includegraphics[width=6cm]{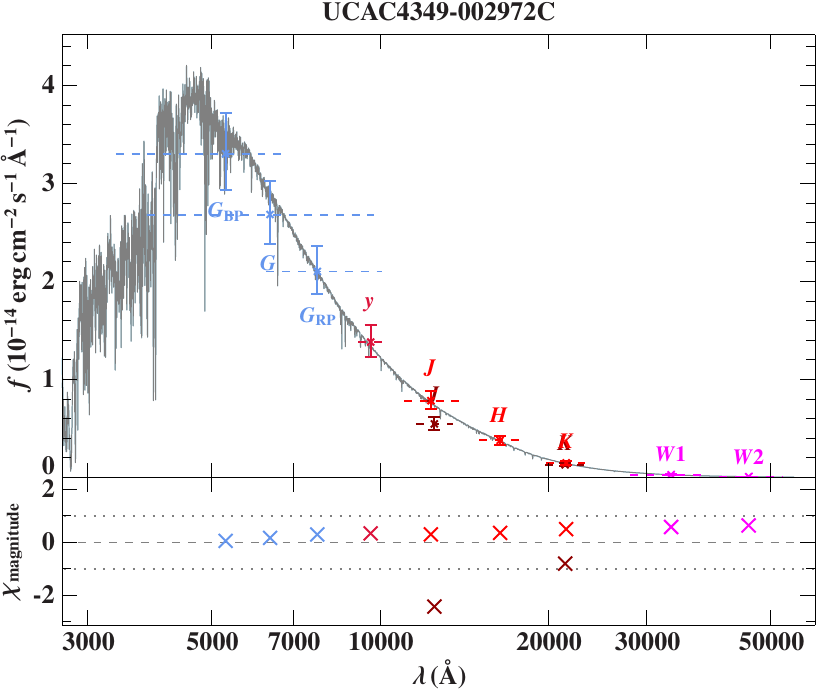}
\includegraphics[width=6cm]{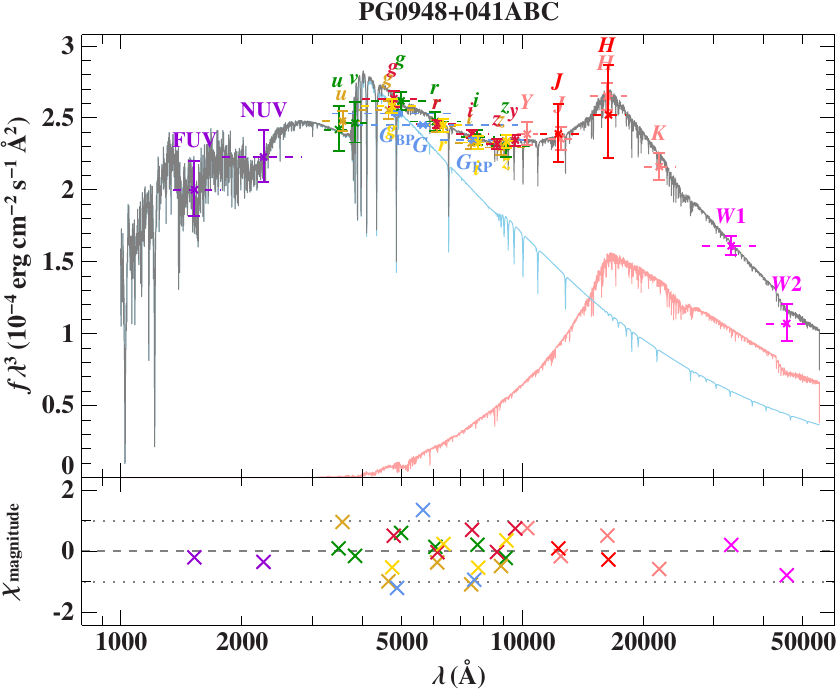}
\includegraphics[width=6cm]{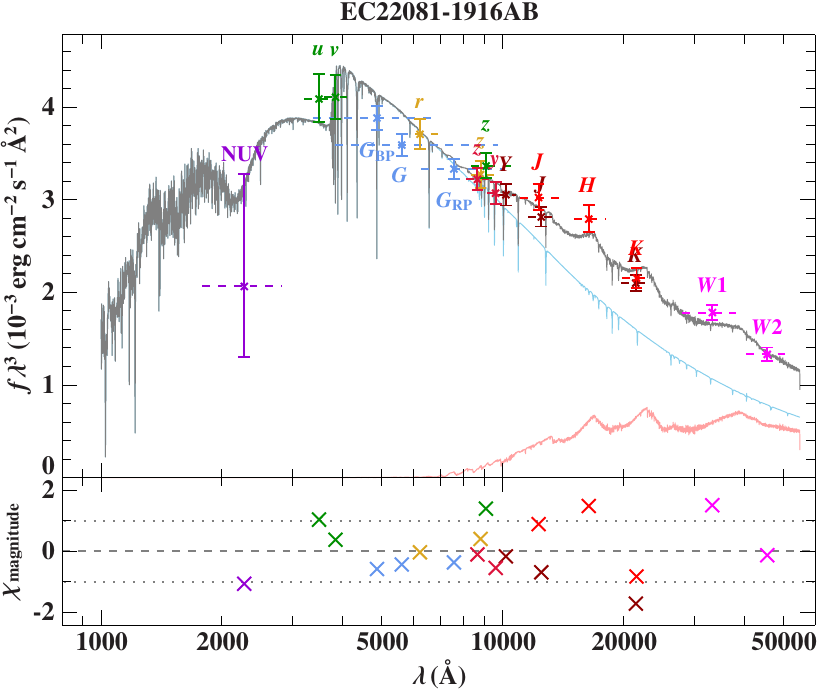}
\includegraphics[width=6cm]{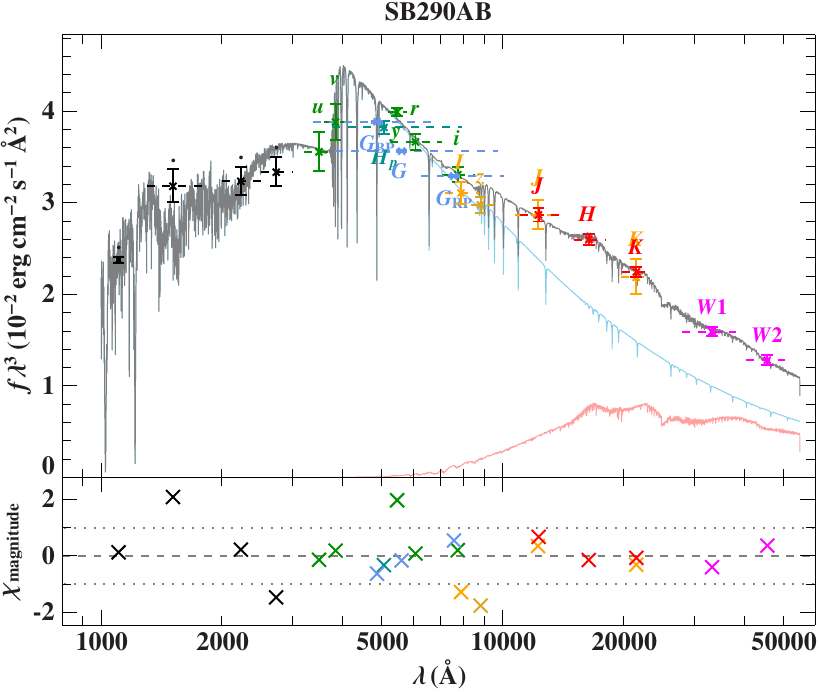}
\includegraphics[width=6cm]{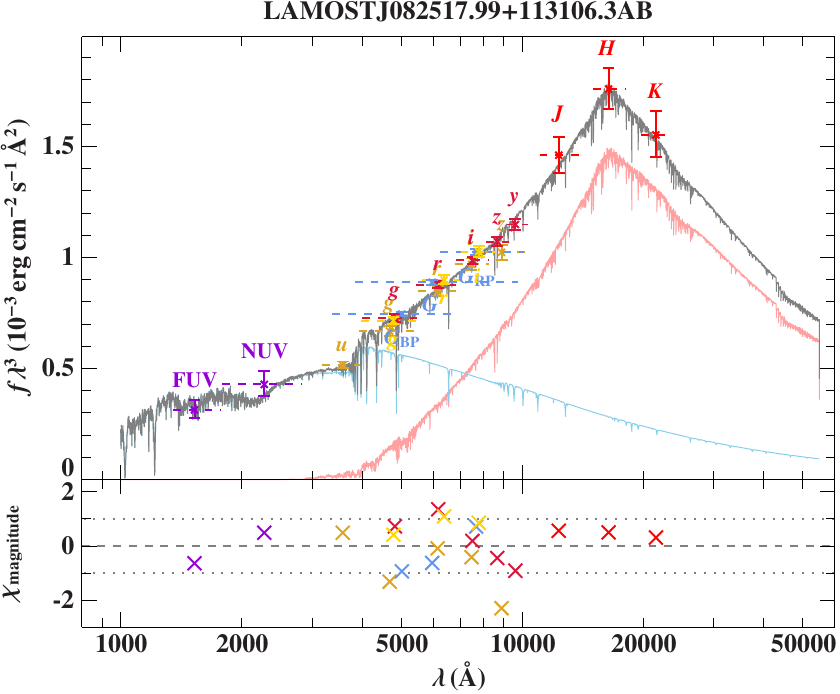}
\includegraphics[width=6cm]{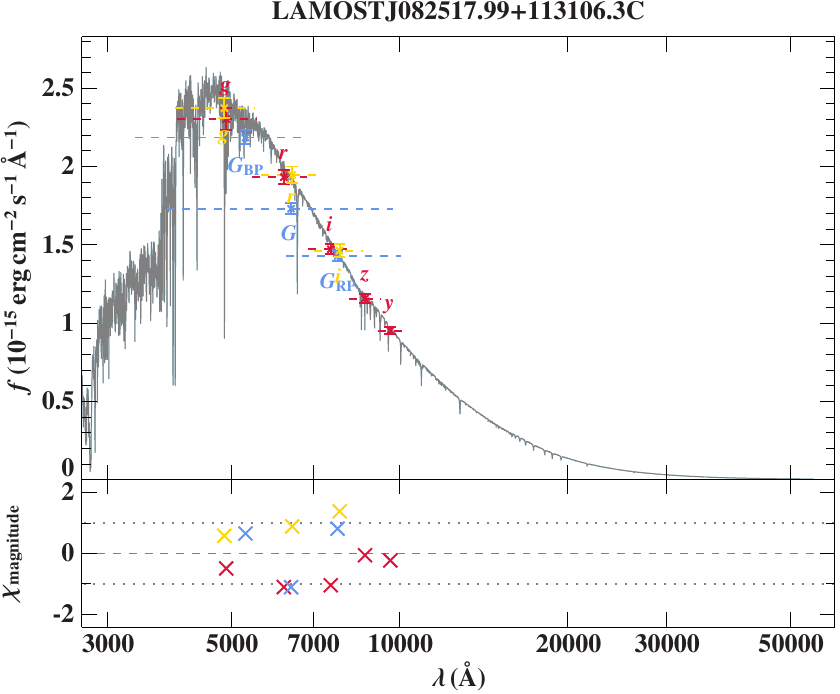}
\caption{Selected fits of SEDs of stars in our sample (see Fig.~\ref{ton139_sed} for details). It has to be pointed out that the scales of both axes are different for the cool resolved companions. In particular, the correction with $\lambda^{3}$ is not applied. First left panel: M3V star SDSS\,J010113.32+312555.3C. First middle panel: G0-7V star PG\,1604+504B. First right panel: F5-9V star UCAC4\,349$-$002972C. Second left panel: (sdB+WD)+K3-6V triple PG\,0948+041ABC. Second middle: Fast rotating sdB+K5-F9V binary EC\,22081$-$1916AB. Second right panel: Fast rotating sdB+K9 binary SB\,290AB. Third left panel: sdB+K0-2V binary LAMOST\,J082517.99+113106.3AB. Third right panel: F0-9V star LAMOST\,J082517.99+113106.3C} 
\label{seds_candidates}
\end{figure*}

LAMOST\,J082517.99+113106.3 was spectroscopically classified as composite sdB by \citet{luo16} and analysed in more detail by \citet{lei23}, who determined typical spectroscopic parameters for the sdB, while the companion was classified as a metal-poor F8V type star with $T_{\rm eff}\sim6200\,{\rm K}$. \citet{schaffenroth19} identified the star as close eclipsing sdB+dM/BD binary of HW\,type with an orbital period of $0.467837\,{\rm d}$. \citet{boudreaux17} detected short-period pulsational variability in GALEX, later confirmed by TESS data \citep{baran23}. We checked ZTF and TESS and could not confirm the periodicity detected by \citet{schaffenroth19} based on a quite noisy ATLAS light curve. A single transient event seen in the TESS data turned out be caused by the asteroid 1244\,Deira passing through. We determined the RV shift of the sdB based on two epochs of LAMOST spectroscopy and found $\Delta RV_{\rm max}=6.7\pm15\,{\rm km\,s^{-1}}$ to be insignificant and inconsistent with an HW Vir system. A resolved, yet close-by ($\Delta \theta=2.66817\pm0.00004\,{\rm arcsec}$) star has been discovered in Gaia DR2 by \citet{pelisoli20} and is confirmed here. Our SED analysis was at first inconclusive, with data points from specific surveys systematically offset of the best solution. We were able to resolve this issue by adding a third unresolved cool component and in this way to disentangle the photometry (see Fig.~\ref{seds_candidates}). LAMOST\,J082517.99+113106.3B is a MS star of K0-2V type, while the resolved component LAMOST\,J082517.99+113106.3C has spectral type F0-9V consistent with the result of \citet{lei23}. The most likely configuration of the system is therefore a post-RLOF sdB+K binary with an outer tertiary separated by $a_{\rm out}=3850\pm149\,{\rm au}$. However, due to still possible degeneracies when assigning the photometric data to the individual components we classify it here as triple candidate only.

Most recently, \citet{deshmukh26} obtained interferometric data for a small set of six known bright composite subdwarf binaries and were able to resolve their components. For the sdO+A8V binary BD$+$10$^{\circ}2357$ \citep{berger80,dawson24} they found evidence for a third component to be confirmed by future observations. We therefore consider BD$+$10$^{\circ}2357$ as a candidate post-RLOF triple system.

A peculiar case is the pulsating sdB AQ\,Col, where pulsation time variations clearly reveal the presence of a compact companion with an orbital period of $486\,{\rm d}$ and a high eccentricity of $e=0.424$ \citep{otani22}. Dependent on the exact configuration of the system, this translates into a separation of the order of an au. In addition, the authors reported an RV shift of $49\,{\rm km\,s^{-1}}$ within $46\,{\rm min}$ indicative of an inner binary with another compact companion and conclude that the system is a triple. Given the rather low resolution of the spectra used ($\sim3.5\,{\rm \AA}$) and our own experience with systematic RV shifts with similar spectra, we are somewhat more conservative and treat this object as a candidate to be confirmed with higher quality data.

The properties of the candidate systems are summarized in Table~\ref{tab:triple_cand}.

\begin{table*}
\caption{\label{tab:triple_cand} Candidate sdO/Bs in triple systems.}
\begin{center}
\begin{tabular}{llll}
\hline
\noalign{\smallskip}
Name                         &  type                  &  $a_{\rm out}$      \\
                             &                        &  [au]               \\
\noalign{\smallskip}                                                             
\hline                                                                           
\noalign{\smallskip}                                                             
EC\,20228$-$3628             &  (sdB+WD?)+F           & $<3700$             \\
GALEX\,J073712.2+264225      &  (sdB+WD?)+K7/sdB+K7?  & $<4200$             \\
KPD\,2254+5444               &  (sdO+WD?)+K8-9        & $2426\pm35$         \\
PG\,1623+386                 &  (sdO+WD?)+G0-6        & $9018\pm751$        \\
PG\,1629+081                 &  CPM unclear           &                     \\
GD\,319                      &  sdB+WD+? CPM unclear  &                     \\
LAMOST\,J082517.99+113106.3  &  (sdB+K0-2)+F0-9?      & $3850\pm149$        \\
BD$+$10$^{\circ}2357$        &  (sdB+A8)+?            &                     \\
AQ\,Col                      &  (sdB+WD)+WD?          & $\sim1$             \\
\noalign{\smallskip}
\hline\hline
\end{tabular}
\end{center}
\end{table*}

\section{Candidates for systems formed by triple evolution}\label{candidates_evolution}

The discarded CPM pair candidate HE\,0430$-$2457 also has an unresolved cool companion. \citet{vos18b} analysed the binary and derived a very low mass of just $\sim0.23\,M_{\rm \odot}$ for the sdB primary concluding that it is likely not a core helium-burning EHB star, but instead the progenitor of a low-mass He-WD. As most likely formation scenario for such a wide He-WD binary they proposed a rather complicated merger of an inner binary in a hierarchical triple. 

SB\,744 is a composite sdB+G1V with a metal-poor MS companion. The sdB shows enrichments of lead and flourine similar to the intermediate He-rich heavy-metal subdwarfs \citep[e.g.][]{dorsch26}, but has a H-rich atmosphere. \citet{nemeth21} propose a combination of mixing and atomic diffusion in the atmosphere to explain the enrichments observed and a merger origin of the sdB as one possible cause for this mixing. In this scenario, SB\,744 would have been a hierarchical triple system before. We consider this scenario rather unlikely for two reasons. First, the orbital parameters of SB\,744 are quite typical for a composite sdB and in all of the other known systems stable RLOF explains the observed properties well. Second, \citet{battich25,dorsch26} showed that the late hot flasher scenario, which was also proposed as alternative scenario for SB\,744 by \citet{nemeth21}, explains the metal abundance pattern of a similar composite iHe-sdOB binary quite well. We therefore conclude that SB\,744 more likely underwent binary and not triple evolution, but still list it as candidate for completeness.

\section{Discarded CPM pairs and triple candidates}\label{discarded}

\subsection{Resolved candidates}

The proposed companions of LAMOST\,J065446.63+244926.8,  GALEX\,J224825.0+271447, GALEX\,J110055.9+105542, and EC\,11429$-$2701 \citep{pelisoli20} do not fulfill the astrometric criteria for CPMs. A similar check against Gaia DR3 revealed that the resolved companion candidates reported for PG\,0105+276, PG\,1558$-$007, and HE\,0430$-$2457 by \citet{heber02} are not physically associated. 

\subsection{Unresolved candidates}

\citet{copperwheat11} identified four candidate composite sdBs with RV variations higher than typical for such wide binaries. PG\,1610+519 does not show an IR excess indicative of a cool companion and turned out to be a close sdB+WD binary \citep{dawson26b}. We confirm PG\,1526+132 to show an IR excess in the SED, but several imaging surveys reveal that it is blended by a background spiral galaxy likely to be the source of the excess. PB\,5333 is a peculiar sdB+K type binary with intermediate period (Schaffenroth et al. in prep.). SDSS\,J205101.72+011259.7 has been classified as sdB+MS binary by \citet{geier15b} and a high RV-variability of $\Delta RV=91.0\pm31.5\,{\rm km\,s^{-1}}$ has been reported. However, the variability turned out not to be statistically significant \citep{geier17a}. We confirm this using 8 individual RV epochs and also detect no LC variations.

\citet{he25b} reported high RV variations ($>45\,{\rm km\,s^{-1}}$) for several composite sdO/B binary candidates in their sample indicative of a triple nature, but did also not rule out blends. We performed spectral and SED analyses of the candidates, checked Gaia DR3 to identify blends, and the literature. PG\,0940+172 shows an IR-excess in the SED indicative of a cool companion star and no resolved blending source in Gaia. \citet{he25b} reported significant variability with a maximum RV shift of $58\pm10\,{\rm km\,s^{-1}}$. We analysed 14 spectra from SDSS and LAMOST and found no significant RV variations ($\log{p}=-1.2$). The star is not variable in LC surveys including TESS.

EC\,12473$-$3046 was reported as composite sdB binary by \citet{copperwheat11}. Time-resolved,  high-resolution spectroscopic follow-up by \citet{vos18a} revealed a moderate RV shift of $27\pm3\,{\rm km\,s^{-1}}$ for the sdB, but within just $36\,{\rm d}$ inconsistent with the usually  long-period orbits of those systems. Furthermore, the companion showed no shifts within $2\,{\rm yr}$, leading the authors to conclude that the system is a post-CE triple. We checked the object and found it to be resolved in Gaia DR3 with an angular separation of just $\sim0.2\,{\rm arcsec}$ and therefore unresolvable from the ground. The astrometry reveals the two stars to be not physically associated. EC\,12473$-$3046 is therefore a candidate for a close sdB binary blended with a cool MS star.

PG\,1119+147 was classified as a cataclysmic variable (CV) by \citet{green86}, which was later called into question by \citet{liu99}. \citet{kepler15} provided the first classification as sdB, \citet{luo16} classified it as sdB with composite spectrum, and \citet{lei23} analysed the spectrum revealing the object as sdB+F3V binary. \citet{he25b} found a maximum RV shift of $21\pm15\,{\rm km\,s^{-1}}$ based on three epochs, which they regard as not significant. \citet{sanchez23} classify the star as variable in ZTF, although it is not listed in any other variability catalogue. In the r-band they found a periodic signal with $P=0.267870\,{\rm d}$ and an amplitude of $\sim0.04\,{\rm mag}$, whereas as period of $0.050686\,{\rm d}$ is reported in the g-band with much higher larger amplitude of $\sim0.19\,{\rm mag}$. We measured the RVs of 39 individual spectra and confirm the star to be not RV-variable with $\log{p}=-0.49$. We also confirm the strong infrared excess in the SED. However, we cannot find any significant variations in ZTF, ATLAS or TESS. In conclusion, this object is most likely a composite sdB binary and not a triple.

LAMOST\,J073756.25+311646.5 was classified as sdB by \citet{lei18}. \citet{luo21} performed a spectroscopic analysis consistent with the results obtained by \citet{lei18} and both assuming a single-lined spectrum without a companion. The star is listed as variable source in numerous light curve catalogues  \citep[e.g.][]{drake14,chen20}, which also led to misclassifications as RR\,Lyr or RS\,CVn star \citep[e.g.][]{clementini23}. \citet{he25a} show the TESS lightcurve of the star, which has the typical shape and period ($P=0.2575\,{\rm d}$) of a reflection effect \citep{schaffenroth22}. \citet{he25b} classify LAMOST\,J073756.25+311646.5 as composite binary and measure $\Delta RV_{\rm max}=127\pm11\,{\rm km\,s^{-1}}$ based on RVs from two spectra taken at different epochs. We confirm the spectroscopic parameters, LC (TESS, ZTF, ATLAS) and RV variability of LAMOST\,J073756.25+311646.5 and also found an IR excess. However, this excess is consistent with an M/K-type star and therefore very likely caused by the close companion itself and not be a third object. We therefore conclude that LAMOST\,J073756.25+311646.5 is a close sdB+M/K and not a triple and will provide a more detailed analysis of the system in Mattig et al. (in prep.).

GALEX\,J084210.3$-$021315 has been classified as sdB+F0V composite binary by \citet{lei23} and no blending source is detected. \citet{he25b} detected significant RV variability with a maximum RV shift of $48\pm10\,{\rm km\,s^{-1}}$. According to our analysis of 13 individual spectra the star is not RV-variable ($\log{p}=-0.002$) and likely also not a composite sdB. The atmospheric parameters $T_{\rm eff}=16976\,{\rm K}$, $\log{g}=4.88$ and $\log{n({\rm He})/n({\rm H})}=-3.5\pm0.04$ are consistent with a single BHB star. The TESS lightcurve shows a sawtooth-like pulsational variability with $P=0.235518\,{\rm d}$.

A few more proposed composite sdB triple candidates with too high RV variations reported by \citet{he25b} are discussed briefly in this paragraph. The SED analysis of FBS\,0203+374 did not show an IR excess and no cool companion could be detected. The composite nature of the LAMOST spectrum is likely caused by a close-by object ($r\sim2.5\,{\rm arcsec}$), which Gaia astrometry reveals as a blend. GALEX\,J071314.5+173459 also shows a single SED, there is no close resolved object detected and a visual inspection of the LAMOST spectrum shows no signs of a cool companion either. We therefore conclude that it is not a composite sdB. GALEX\,J073124.4+371301 has been classified as sdB+F5V composite and analysed by \citet{lei23}. However, a physically unrelated F-type star is located nearby ($r\sim6.2\,{\rm arcsec}$) and we suspect that the composite nature is caused by a blend. HD\,76431 is a well-known single post-HB star \citep{khalack14}, which has been misclassified as composite sdB. PG\,1348+369 is a known close binary with a rather long period of $\sim3.32\,{\rm d}$ showing a very strong reflection effect and emission components in the optical and infrared spectral lines \citep{maxted08}. The primary is therefore very likely not an sdO/B, but a very hot WD similar to other pre-CV systems \citep[e.g.][]{aungwerojwit07}.

UCAC4\,683$-$002060 was confirmed as composite sdB binary by \citet[][who named it sdB\_b1]{lei23}. It has an astrometric solution in Gaia DR3 indicating a very highly eccentric orbit ($e=0.50\pm0.09$), which led \citet{lei23} to the conclusion that it might have formed from a hierarchical triple system instead of stable RLOF in a binary. We are more skeptical because on one hand eccentric orbits are common among composite sdB+FGK binaries and on the other hand the eccentricities of the astrometric orbits of those binaries seem to be systematically higher than the ones derived from their RV curves \citep{molina26}. We suspect an issue with the Gaia eccentricities, refrain from any conclusions based on those for the moment, and wait for Gaia DR4 to check the system again.

\section{Mass-loss at sdO/B formation and widening of orbits}\label{massloss}

If the mass loss is slow compared with the outer orbital period $P_\mathrm{out}$, the outer orbit widens by $w = a_\mathrm{f}/a_\mathrm{i} = M_\mathrm{i}/M_\mathrm{f}$, where $M_\mathrm{i}$ and $M_\mathrm{f}$ are the initial and final total masses. If it is sudden, an initially circular orbit stays bound only for $\mu = M_\mathrm{f}/M_\mathrm{i} > 0.5$ and then widens by $w = \mu/(2\mu - 1)$ \citep{hills83}. CE ejection is sudden for every tertiary in our sample. Stable RLOF lasts $10^{3}-10^{4}\,{\rm yr}$ \citep{vos20}, which for a total mass of $\sim2\,M_{\rm \odot}$ equals $P_\mathrm{out}$ at $a_\mathrm{out} \approx 100-600\,{\rm au}$. RLOF is therefore slow for tertiaries within a few hundred au and sudden for wider ones. Because most tertiaries in our sample lie at $\gtrsim1000\,{\rm au}$, where RLOF is sudden or close to it, we give both limits in the examples below.

A $1.1\,M_{\rm \odot}$ star loses about $0.53\,M_{\rm \odot}$ in single-star evolution \citep{cunningham23}, which widens the orbit of a companion of similar mass by $w\simeq1.3$. In a post-RLOF sdB triple with $M_{\mathrm{i},1}=1.2$\,$M_\odot$, $M_{\mathrm{i},2}=M_{\mathrm{i},3}=1.0\,M_{\rm \odot}$ and a $0.5\,M_{\rm \odot}$ sdB, fully non-conservative transfer gives $w=1.3$ for slow and $1.4$ for sudden mass loss, while conservative transfer leaves the outer orbit unchanged. Most of our triples, however, are post-CE systems with WD companions. An sdB and a WD of similar mass that formed from two $\sim1.0\,M_{\rm \odot}$ stars have lost $\sim1.0\,M_{\rm \odot}$ in total, so for $M_{\mathrm{i},3} = 1.0\,M_{\rm \odot}$ the orbit widens by $w=1.5$ if the loss was slow and by 2.0 if it was a single sudden episode from a circular orbit.

Intermediate-mass progenitors lose several solar masses. GALEX\,J070134.1$-$671739 contains a $0.6\,M_{\rm \odot}$ sdB and a $0.8\,M_{\rm \odot}$ WD, whose single-star progenitors would have had $5.0\,M_{\rm \odot}$ \citep{arancibia24} and $3.4\,M_{\rm \odot}$ \citep{cunningham23}. If both envelopes were lost from the system, $\Delta M \simeq 7\,M_{\rm \odot}$ and $\mu\simeq0.24$ for a $0.8\,M_{\rm \odot}$ tertiary. Slow loss would then widen the orbit by $w\simeq4$, whereas sudden loss would unbind a circular orbit. In a Monte Carlo calculation of two sudden mass-loss episodes at random orbital phase, 45--50 per cent of outer orbits survive for a thermal initial eccentricity distribution and 25--30 per cent for initially circular orbits, and the survivors widen by a median factor of $\sim3$. The WD progenitor may, however, have been the initially more massive star and transferred its envelope largely conservatively to the sdB progenitor, which then evolved as a blue straggler into a massive sdB. Only the envelope of the sdB progenitor is then lost, so $\Delta M\simeq4.4\,M_{\rm \odot}$ and $\mu \simeq0.33$. The orbit then widens by $w\simeq3$ for slow loss and, for sudden loss and a thermal eccentricity distribution, survives in $\sim47$ per cent of cases with a median widening of $\sim2$. Disruption by passing stars and the Galactic tide removes less than 1 per cent of such systems in the $\sim10^{8}\,{\rm yr}$ since the widening \citep{jiang10}. GALEX\,J070134.1$-$671739 indeed has the widest tertiary in our sample.

Single sdBs may instead form from the merger of two He WDs, whose progenitors have masses of $1-2\,M_{\rm \odot}$ \citep[e.g.][]{li19}. For the ultra-wide binary PG\,1604+504, two $2\,M_{\rm \odot}$ progenitors and a $\sim1.0\,M_{\rm \odot}$ companion give $\Delta M=3.5\,M_{\rm \odot}$ and $\mu \simeq0.3$. Sudden loss would then unbind a circular orbit, whereas slow loss would widen it by $w\simeq3.3$.

\section{Spectral energy distributions}

\section{Parameters}

\begin{landscape}

\begin{table}
\caption{\label{tab:triples_wide} Astrometry and photometry of triples, wide binaries, and triple/binary candidates}
\begin{tabular}{lrrrrrrrrrr}
\hline
\noalign{\smallskip}
Name                          & Gaia\,ID             & $G$        & $G_{\rm BP}-G_{\rm RP}$ & $\varpi$          & $\mu_{\rm \alpha}\cos{\delta}$ & $\mu_{\rm \delta}$     & $\Delta \theta$        & $\Re$               & ref \\
                              &                      & [mag]      & [mag]                   & [mas]             & [${\rm mas\,yr^{-1}}$]         & [${\rm mas\,yr^{-1}}$] & [arcsec]               &                     &    \\
\noalign{\smallskip}                                                                                                                                                                                                     
\hline                                                                                                                                                                                                                   
\noalign{\smallskip}                                                                                                                                                                                                     
PG\,1718+519AB                & 1415898405068162176  & $13.79$    &  $0.30$                 &                   & $-12.9\pm1.5$                  & $13.1\pm1.3$           & $0.24\pm0.05$          &                     & 2,8,10 \\
PG\,1718+519C                 &                      & $\sim14.5$ &                         &                   &                                &                        &                        &                     &     \\
TON\,1281AB                   & 723000539612586752   & $13.33$    &  $0.27$                 & $1.2495\pm0.0729$ & $-23.421\pm0.072$              & $-23.852\pm0.073$      & $0.22\pm0.05$          &                     & 2,8   \\
TON\,1281C                    &                      & $\sim17.0$ &                         &                   &                                &                        &                        &                     &     \\
TON\,139AB                    & 1463780590268542592  & $13.24$    &  $0.26$                 &                   & $-14.7\pm1.7$                  & $-5.4\pm1.7$           & $0.32\pm0.05$          &                     & 2,8,9 \\
TON\,139C                     &                      & $\sim13.6$ &                         &                   &                                &                        &                        &                     &     \\
GALEX\,J175340.5$-$500741ABC  & 5947131955116293760  & $13.01$    &  $0.44$                 & $1.2486\pm0.5691$ & $-10.259\pm0.575$              & $-7.958\pm0.417$       &                        &                     &   \\
SDSS\,J010113.32+312555.3AB   & 312628749626419328   & $13.06$    &  $-0.33$                & $1.7782\pm0.0362$ & $-8.974\pm0.034$               & $-11.310\pm0.030$      & $6.79065\pm0.00022$    & $0.00042$           & 3 \\
SDSS\,J010113.32+312555.3C    & 312628745331966976   & $18.65$    &  $2.26$                 & $1.7178\pm0.2088$ & $-9.191\pm0.213$               & $-11.472\pm0.190$      &                        &                     &   \\
UCAC4\,349$-$002972AB         & 5127985239670690304  & $12.03$    &  $-0.49$                & $1.9025\pm0.0673$ & $26.645\pm0.076$               & $15.853\pm0.073$       & $11.12694\pm0.00007$   & $0.000001$          & TW \\
UCAC4\,349$-$002972C          & 5127985308390337536  & $12.44$    &  $0.76$                 & $1.9649\pm0.0176$ & $26.504\pm0.019$               & $16.012\pm0.020$       &                        &                     &   \\
PG\,0948+041ABC               & 3849462024992532608  & $15.86$    &  $-0.22$                & $0.4480\pm0.0536$ & $-11.590\pm0.058$              & $-8.009\pm0.037$       & $<2.5$                 &                     & 1   \\
EC\,05015-2831AB              & 4877263019073081600  & $12.27$    &  $0.29$                 & $1.7838\pm0.0177$ & $7.286\pm0.016$                & $20.771\pm0.017$       & $20.92868\pm0.00007$   & $0.005$             & 3 \\
EC\,05015-2831C               & 4877263023370516096  & $17.32$    &  $2.06$                 & $1.7061\pm0.0628$ & $7.231\pm0.057$                & $20.513\pm0.061$       &                        &                     &   \\
FBS\,2253+335AB               & 1891098500140100352  & $12.75$    &  $-0.26$                & $2.0683\pm0.0383$ & $11.477\pm0.032$               & $-1.491\pm0.034$       & $26.0210\pm0.00004$    & $0.00097$           & 3 \\
FBS\,2253+335C                & 1891098500140101120  & $12.89$    &  $0.92$                 & $2.1286\pm0.0166$ & $11.437\pm0.057$               & $-1.308\pm0.015$       &                        &                     &   \\
GALEX\,J070134.1$-$671739A    & 5280973147283545344  & $13.13$    &  $-0.39$                & $2.1771\pm0.0254$ & $-5.700\pm0.032$               & $13.354\pm0.030$       & $136.30337\pm0.00004$  & $0.0063$            & TW \\
GALEX\,J070134.1$-$671739B    & 5280973525240620928  & $14.91$    &  $1.28$                 & $2.2145\pm0.0184$ & $-5.740\pm0.025$               & $13.324\pm0.022$       &                        &                     &   \\
\noalign{\smallskip}                                                                                                                                                                                                             
\hline                                                                                                                                                                                                                           
\noalign{\smallskip}                                                                                                                                                                                                  
CPD$-$73\,420A                & 5262163664424670848  & $11.74$    &  $-0.17$                & $3.2434\pm0.0322$ & $-11.052\pm0.037$              & $116.531\pm0.041$      & $1.74144\pm0.00005$    & $2.5\times10^{-10}$ & 3 \\
CPD$-$73\,420B                & 5262163664426978816  & $12.11$    &  $0.68$                 & $3.2926\pm0.0122$ & $-11.538\pm0.014$              & $116.936\pm0.061$      &                        &                     &   \\
GALEX\,J063952.0+515658A      & 992534888766785024   & $11.94$    &  $-0.38$                & $3.0267\pm0.0455$ & $-25.590\pm0.049$              & $-25.165\pm0.046$      & $6.98042\pm0.00006$    & $0.0000038$      & 3 \\
GALEX\,J063952.0+515658B      & 992534888766784640   & $13.81$    &  $1.21$                 & $3.0526\pm0.0154$ & $-25.647\pm0.018$              & $-25.019\pm0.017$      &                        &                  &   \\
PG\,1618+563B                 & 1429755412672689536  & $13.69$    &  $-0.33$                & $1.3361\pm0.0478$ & $-6.436\pm0.057$               & $-4.589\pm0.063$       & $3.60334\pm0.00006$    & $0.000042$       & 3 \\
PG\,1618+563A                 & 1429755374017588608  & $12.64$    &  $0.62$                 & $1.4207\pm0.0109$ & $-6.362\pm0.013$               & $-4.453\pm0.014$       &                        &                  &   \\
PG\,1411+590A                 & 1659750327258228352  & $16.20$    &  $-0.31$                & $0.6343\pm0.0412$ & $-1.870\pm0.051$               & $-0.571\pm0.045$       & $1.91356\pm0.00012$    &                  & 3 \\
PG\,1411+590B                 & 1659750327258228224  & $17.88$    &  $1.20$                 & $0.6301\pm0.0884$ & $-1.890\pm0.118$               & $-0.628\pm0.095$       &                        &                  &   \\
LAMOST\,J082517.99+113106.3AB  & 601188910547673728   & $14.63$    &  $0.25$                 & $0.6931\pm0.0269$ & $-5.058\pm0.029$               & $-0.694\pm0.021$       & $2.66817\pm0.00004$    &                  & 3 \\
LAMOST\,J082517.99+113106.3C  & 601188910547673600   & $15.41$    &  $0.79$                 & $0.6233\pm0.0324$ & $-5.009\pm0.035$               & $-0.691\pm0.026$       &                        &                  &   \\
GALEX\,J172125.7+090311A      & 4491274930955326080  & $15.60$    &  $-0.22$                & $0.5638\pm0.0363$ & $0.207\pm0.036$                & $-10.016\pm0.030$      & $4.86325\pm0.00006$    &                  & 3 \\
GALEX\,J172125.7+090311B      & 4491274930955325440  & $16.78$    &  $1.36$                 & $0.5641\pm0.0554$ & $0.227\pm0.054$                & $-10.035\pm0.045$      &                        &                  &   \\
KIC\,6188286A                 & 2103959862471941632  & $14.04$    &  $-0.40$                & $1.5749\pm0.0263$ & $-0.626\pm0.028$               & $-9.014\pm0.031$       & $15.91088\pm0.00019$   &                     & 3 \\
KIC\,6188286B                 & 2103959858173621760  & $18.87$    &  $2.64$                 & $1.6061\pm0.1591$ & $-0.645\pm0.170$               & $-8.935\pm0.184$       &                        &                     &   \\
UCAC4\,190$-$121347A          & 5981257806743601792  & $13.27$    &  $-0.21$                & $2.4318\pm0.0262$ & $13.556\pm0.027$               & $10.060\pm0.023$       & $42.32118\pm0.00008$   & $0.00237$        &TW \\
UCAC4\,190$-$121347B          & 5981257909822816256  & $17.17$    &  $2.11$                 & $2.3366\pm0.0758$ & $13.650\pm0.078$               & $10.069\pm0.066$       &                        &                  &   \\
Feige\,91A                    & 1660055029417965952  & $13.40$    &  $-0.45$                & $2.1339\pm0.0278$ & $-18.908\pm0.036$              & $3.654\pm0.033$        & $39.78709\pm0.00010$   & $0.00028$           & 3   \\
Feige\,91B                    & 1660055098137442944  & $17.43$    &  $2.47$                 & $2.2479\pm0.0717$ & $-18.894\pm0.095$              & $3.758\pm0.086$        &                        &                     &     \\
PG\,1604+504A                 & 1400555201338170112  & $12.93$    &  $-0.44$                & $2.4369\pm0.0366$ & $-40.677\pm0.041$              & $20.534\pm0.049$       & $99.62319\pm0.00005$   & $0.00937$        &TW \\
PG\,1604+504B                 & 1400555510575816960  & $12.75$    &  $0.94$                 & $2.4742\pm0.0112$ & $-40.624\pm0.012$              & $20.663\pm0.015$       &                        &                  &   \\
\noalign{\smallskip}                                                                                                                                                                                                                
\hline                                                                                                                                                                                                                              
\noalign{\smallskip}                                                                                                                                                                                                     
EC\,20228$-$3628              & 6695130162152964480  & $13.74$    &  $0.29$                 & $0.6999\pm0.0214$ & $0.550\pm0.021$                & $-9.143\pm0.017$       & $<2.5$                 &                     & 6 \\
GALEX\,J073712.2+264225       & 872072016870129024   & $15.07$    &  $0.10$                 & $0.6281\pm0.0363$ & $8.487\pm0.042$                & $-1.554\pm0.034$       & $<2.5$                 &                     & 7 \\
KPD\,2254+5444AB              & 2002880555945732992  & $14.37$    &  $0.02$                 & $1.4087\pm0.0206$ & $4.814\pm0.022$                & $1.472\pm0.018$        & $3.41732\pm0.00007$    & $0.00017$           & 3 \\
KPD\,2254+5444C               & 2002880555945731968  & $16.96$    &  $1.78$                 & $1.4356\pm0.0596$ & $4.800\pm0.066$                & $1.552\pm0.054$        &                        &                     &   \\
PG\,1623+386AB                & 1332156747638095488  & $15.90$    &  $-0.23$                & $0.4601\pm0.0383$ & $-5.269\pm0.035$               & $-27.130\pm0.049$      & $4.14916\pm0.00010$    &                     & 3 \\
PG\,1623+386C                 & 1332156747638095360  & $16.67$    &  $0.99$                 & $0.3852\pm0.0722$ & $-5.338\pm0.066$               & $-26.944\pm0.090$      &                        &                     &   \\
\noalign{\smallskip}
\hline\hline
\end{tabular}
References: $^{1}$\citet{schaffenroth22}, $^{2}$\citet{heber02}, $^{3}$\citet{pelisoli20}, $^{4}$\citet{geier15b}, $^{5}$\citet{lei23}, $^{6}$\citet{copperwheat11}, $^{7}$\citet{he25b}. $^{8}$The uncertainty on the 
angular separation has been estimated based on the resolution provided in the HST/WFPC2 \href{https://www.stsci.edu/files/live/sites/www/files/home/hst/instrumentation/legacy/wfpc2/_documents/wfpc2_ihb.pdf}{manual}. Ground-based proper motions taken from $^{8}$\citet{roeser10} and $^{9}$\citet{zacharias13}.
\end{table}

\end{landscape}

\newpage

\begin{table*}
\caption{\label{tab:spectro} Spectroscopic and spectrophotometric parameters of sdO/Bs triples, wide binaries and triple/binary candidates}
\begin{center}
\begin{tabular}{lrrrrrr}
\hline
\noalign{\smallskip}
Name                          & $T_{\rm eff}$           & $\log{g}$                 & $\log{n({\rm He})/n({\rm H})}$ & $v_{\rm rad}$            &   $M$                      & ref    \\
                              & [K]                     &                           &                                & [${\rm km\,s^{-1}}$]     &   [$M_{\rm \odot}$]        &        \\
\noalign{\smallskip}                                                                                                                                           
\hline                                                                                                                                                         
\noalign{\smallskip}                                                                                                                                           
PG\,1718+519AB                & $34000\pm1000$          & $5.37\pm 0.16$            &                                & $-69.2\pm10.1$           &                            & 1,2    \\
TON\,139AB                    & $27400_{-1700}^{+2200}$ & 5.8:                      &                                & $16.36_{-0.92}^{+0.99}$  &                            & TW     \\
GALEX\,J175340.5$-$500741AB   & $32430_{-570}^{+880}$   & $5.95\pm0.18$             & $-2.25_{-1.04}^{+0.31}$        &                          &                            & 5    \\
SDSS\,J010113.32+312555.3AB   & $26490\pm276$           & $5.51\pm0.06$             & $-2.93\pm0.06$                 & $\sim32$                 &                            & TW     \\
UCAC4\,349$-$002972AB         & $45693\pm1291$          & $5.64\pm0.08$             & $-2.85\pm0.11$                 & $29.6\pm3.8$             &   $0.54_{-0.10}^{+0.12}$   & 3,4    \\
PG\,0948+041AB                & $29800\pm300$           & $5.48\pm0.04$             & $-2.8\pm0.3$                   & $111.1\pm2.5$            &                            & 6      \\
FBS\,2253+335AB               & $27637\pm282$           & $5.49\pm0.06$             & $-2.91\pm0.05$                 & $-70.9\pm2.0$            &   $0.50_{-0.07}^{+0.08}$   & 3,4    \\
GALEX\,J070134.1$-$671739AB   & $32830\pm372$           & $5.94\pm0.06$             & $-2.12\pm0.05$                 & $-3.19\pm6.30$           &   $0.57^{+0.10}_{-0.08}$   & 3,4    \\
\noalign{\smallskip}                                                                                                                                       
\hline                                                                                                                                                     
\noalign{\smallskip}                                                                                                                                
CPD$-$73\,420A                & $29940_{-160}^{+900}$   & $5.45_{-0.15}^{+0.07}$    & $<-3.21$                       & $-4.6\pm20$              &                            & 5,4    \\
GALEX\,J063952.0+515658A      & $29331\pm300$           & $5.60\pm0.06$             & $-2.67\pm0.05$                 & $118\pm10$               &   $0.48^{+0.08}_{-0.07}$   & 3,4    \\
PG\,1618+563B                 & $35405_{-497}^{+449}$   & $5.83\pm0.07$             & $-1.69\pm0.06$                 &                          &   $0.52_{-0.09}^{+0.11}$   & 7      \\
PG\,1411+590A                 & $26750\pm287$           & $5.82\pm0.06$             & $-3.52\pm0.09$                 & $-0.3\pm10.3$            &   $0.44\pm0.07$            & TW     \\
LAMOST\,J082517.99+113106.3A  & $32480\pm500$           & $5.88\pm0.05$             & $-1.27\pm0.04$                 &                          &                            & 2      \\
GALEX\,J172125.7+090311A      & $25750\pm347$           & $5.52\pm0.07$             & $-2.97\pm0.10$                 & $-30\pm7$                &   $0.7\pm0.1$              & TW     \\
KIC\,6188286A                 & $31920\pm346$           & $5.86\pm0.07$             & $-1.75\pm0.05$                 & $62.0\pm1.8$             &   $0.40\pm0.07$            & TW     \\
UCAC4\,190$-$121347A          & $27642\pm287$           & $5.80\pm0.06$             & $-4.31\pm0.05$                 & $-29\pm25$               &   $0.52_{-0.07}^{+0.08}$   & 3,4    \\
Feige\,91A                    & $30135\pm317$           & $5.96\pm0.06$             & $-2.04\pm0.04$                 & $-22.6\pm3.3$            &   $0.49_{-0.07}^{+0.09}$   & 3,4    \\
PG\,1604+504A                 & $29585\pm309$           & $5.83\pm0.06$             & $-1.62\pm0.05$                 & $-55.5\pm11.1$           &   $0.45_{-0.06}^{+0.08}$   & 3,4    \\
\noalign{\smallskip}                                                                                                                                              
\hline                                                                                                                                                            
\noalign{\smallskip}                                                                                                                                           
KPD\,2254+5444AB              & $43300\pm1372$          & $5.87\pm0.12$             & $-2.53\pm0.18$                 & $-3\pm11$                &                            & TW     \\
PG\,1623+386AB                & $43100_{-1127}^{+1183}$ & $5.92\pm0.10$             & $-2.07_{-0.18}^{+0.12}$        &                          &                            & TW     \\
\noalign{\smallskip}
\hline\hline
\end{tabular}
\end{center}
References: This work (TW), $^{1}$\citet{heber02}, $^{2}$\citet{lei23}, $^{3}$\citet{dawson26a}, $^{4}$\citet{dawson26b}, $^{5}$\citet{nemeth12},  
$^{6}$\citet{kupfer15}, $^{7}$\citet{latour26}.

\end{table*}

\renewcommand{\arraystretch}{1.2}
\begin{table*}
\caption{\label{tab:rescomp} SED and spectroscopic parameters of cool companions}
\begin{center}
\begin{tabular}{lrrrr}
\hline
\noalign{\smallskip}
Name                          & $T_{\rm eff}$             &  $L$                          &  $v_{\rm rad}$         &   ref       \\
                              & [K]                       &  [$L_{\rm \odot}$]            &  [${\rm km\,s^{-1}}$]  &             \\
\noalign{\smallskip}
\hline
\noalign{\smallskip}
LAMOST\,J082517.99+113106.3C  &  $6600_{-600}^{+600}$     &  $1.7_{-0.60}^{+0.80}$       &                        &  TW         \\
TON\,139B                     &  $6360_{-170}^{+160}$     &  $1.5_{-0.4}^{+0.5}$          &  $20.9\pm0.9$          &  TW,1       \\
PG\,1618+563A                 &  $6250_{-110}^{+100}$     &  $3.2_{-0.5}^{+0.5}$          &                        &  TW         \\
GALEX\,J175340.5$-$500741C    &  $6210_{-200}^{+210}$     &  $2.7_{-0.8}^{+8.4}$          &                        &  TW         \\
UCAC4\,349$-$002972C          &  $6050_{-80}^{+520}$      &  $2.05_{-0.22}^{+0.69}$       &  $26.93\pm1.60$        &  TW,2       \\
FBS\,2253+335C                &  $6030_{-50}^{+70}$       &  $1.16_{-0.07}^{+0.08}$       &  $-72.24\pm1.39$       &  TW,2       \\
TON\,1281B                    &  $5970_{-70}^{+90}$       &  $1.4_{-0.7}^{+0.7}$          &                        &  TW,3       \\
PG1718+519B                   &  $5910_{-130}^{+70}$      &  $0.93_{-0.22}^{+0.28}$       &                        &  TW,4       \\
PG\,1623+386C                 &  $5860_{-250}^{+280}$     &  $1.5_{-0.5}^{+0.9}$          &                        &  TW         \\
PG\,1604+504B                 &  $5800_{-240}^{+150}$     &  $1.2_{-0.18}^{+0.14}$        &  $-64.10\pm1.47$       &  TW,2       \\
GALEX\,J063952.0+515658B      &  $5300_{-230}^{+260}$     &  $0.36_{-0.07}^{+0.09}$       &  $112.94\pm2.61$       &  TW,2       \\
CPD$-$73\,420B                &  $5270_{-220}^{+310}$     &  $0.69_{-0.17}^{+0.22}$       &  $-19.94\pm2.47$       &  TW,2       \\
LAMOST\,J082517.99+113106.3B  &  $5170_{-140}^{+150}$     &  $0.86_{-0.20}^{+0.25}$       &                        &  TW         \\
GALEX\,J172125.7+090311B      &  $5000_{-210}^{+220}$     &  $0.73_{-0.17}^{+0.23}$       &                        &  TW         \\ 
GALEX\,J070134.1$-$671739B    &  $4900_{-110}^{+80}$      &  $0.237_{-0.018}^{+0.018}$    &                        &  TW         \\
PG\,0948+041C                 &  $4510_{-200}^{+180}$     &  $0.15_{-0.04}^{+0.06}$       &  $86\pm16$             &  TW,5       \\
PG\,1411+590B                 &  $4410_{-90}^{+90}$       &  $0.16_{-0.04}^{+0.06}$      &                        &  TW         \\
KPD\,2254+5444C               &  $3940_{-40}^{+40}$       &  $0.127_{-0.012}^{+0.013}$    &                        &  TW         \\
EC\,05015-2831C               &  $3657_{-15}^{+21}$       &  $0.056_{-0.005}^{+0.005}$    &                        &  TW         \\ 
UCAC4\,190$-$121347B          &  $3577_{-16}^{+17}$       &  $0.037_{-0.003}^{+0.004}$    &                        &  TW         \\
Feige\,91C                    &  $3410_{-60}^{+110}$      &  $0.035_{-0.003}^{+0.003}$    &                        &  TW         \\
SDSS\,J010113.32+312555.3C    &  $3400_{-19}^{+21}$       &  $0.021_{-0.005}^{+0.007}$    &                        &  TW         \\
KIC\,6188286B                 &  $3282_{-34}^{+30}$       &  $0.025_{-0.005}^{+0.007}$  &                        &  TW         \\
\noalign{\smallskip}                                                                          
\hline\hline                                                                                 
\end{tabular}
\end{center}
References: This work (TW), $^{1}$\citet{heber02}, $^{2}$\citet{gaia23a}, $^{3}$ based on spectrophotometric distance, $^{4}$\citet{maxted01}, $^{5}$\citet{kupfer15}.
\end{table*}

\begin{table}
\caption{\label{tab:merger} Post-merger triple evolution candidates}
\begin{tabular}{lrrr}
\hline
\noalign{\smallskip}
Name                          & Gaia\,ID              &  class               &   ref       \\
\noalign{\smallskip}
\hline
\noalign{\smallskip}
Ton\,S\,144                   & 2335246080444203520   &  eHe-sdO+G8-K2       &  2        \\
MCT\,0016$-$3212              & 2316462680926136960   &  He-sdO+F9-G5        &  3        \\
EC\,00468$-$5440              & 4921084329876536448   &  iHe-sdOB+K1-3       &  2,4      \\
SDSS\,J014326.12+323439.7     & 305426398708664832    &  eHe-sdO+K3-6        &  5,4      \\
HE\,0302$-$3328               & 5051450747818736000   &  eHe-sdO+K4-9        &  2        \\
HD\,283048                    & 67303928533459968     &  He-sdO+F3-5         &  6        \\
LB\,1721                      & 4779307463731785088   &  eHe-sdO+G6-9        &  2,4      \\
LB\,1741                      & 4777646032942511872   &  eHe-sdO+K8-M2       &  2        \\
SALT\,J055435.97$-$393722.38  & 2883459794914510848   &  iHe-sdO+K2-4        &  2        \\
TYC\,1337$-$283$-$1           & 3372847992330852352   &  He-sdO+A0           &  7        \\
GALEX\,J072824.7+414953       & 948767385313600128    &  iHe-sdOB+K3-7       &  5,4,8    \\
SALT\,J075055.56$-$494310.53  & 5517247368476550016   &  eHe-sdO+M0-5        &  2        \\
PG\,0823+546                  & 1032088994940884224   &  He-sdO+G6-K4        &  9,4$\dagger$  \\
%SDSS\,J085422.39+013650.9     & 577615106369494528    &  He-sdOB+F4-5        &           \\
EC\,10475$-$2703              & 5457435108454471424   &  iHe-sdO+G4-K5       &  1,2,4$\dagger$ \\
PG\,1203$-$108                & 3574711931980454528   &  He-sdO+G0-K3        &  3,4      \\
PG\,1258+012                  & 3689564206493682816   &  iHe-sdOB+K2-3       &  3,8      \\
PG\,1526+440                  & 1394450575341582464   &  He-sdO+K-M          &  4        \\
GALEX\,J153526.1+211441       & 1211366667953907328   &  eHe-sdOB+K2-3       &  10,4,8   \\
HS\,1536+0944                 & 1165071009310870912   &  He-sdOB+G8-K0       &  11,8     \\
SDSS\,J161437.93+231705.8     & 1301900627183028864   &  eHe-sdOB+sdF        &  4,8      \\
SDSS\,J164042.90+311734.6     & 1312562453998303360   &  eHe-sdOB+G9-K4      &  10,4,8   \\
LAMOST\,J172034.20+145939.4   & 4543461802960729728   &  He-sdOB+F1-4        &  5        \\
SALT\,J173035.3$-$655032      & 5813660005227444224   &  iHe-sdO+G0-K3       &  1,2      \\
GALEX\,J182242.8+432037       & 2114626499648169984   &  He-sdOB+K3-M6       &  4$\dagger$       \\
GALEX\,J184054.0$-$595546     & 6636385111308663424   &  eHe-sdO+F9-G7       &  1,2      \\
CD$-$51\,11879                & 6657580461377719936   &  He-sdO+K3-6         &  12,13,4$\dagger$ \\
EC\,20187$-$4939              & 6667819869569857920   &  eHe-sdOB+M0-5       &  1,2,4$\dagger$   \\
EC\,20221$-$6249              & 6429967711751930368   &  eHe-sdO+F4-K1       &  1,2,4$\dagger$   \\
%SDSS\,J203426.66+143652.8     & 1804505912140447104   &  iHe-sdO+K6-M1       &  10,4$\dagger$     \\
EC\,21098$-$1848              & 6833718925613447936   &  He-sdO+K3-4         &  4        \\
EC\,21125$-$7013              & 6375472376424837248   &  eHe-sdO+K9-M6       &  1,2,4$\dagger$   \\
PG\,2158+082                  & 2724882872133120512   &  eHe-sdO+G3-K3       &  12       \\
%GALEX\,J220324.4+374947       & 1955730782921780224   &  He-sdO+K            &           \\
BPS\,CS\,22956$-$0094         & 6404530097924835968   &  iHe-sdOB+K5-6       &  1,2,4    \\
PHL\,364                      & 2653065864983035392   &  eHe-sdO+G5-K0       &  5,8      \\
\noalign{\smallskip}
\hline
\noalign{\smallskip}
SB\,290                       & 5000760581717433088   &  sdB+K9              &  14,4$\dagger$,TW \\
EC\,22081$-$1916              & 6822231953975577600   &  sdB+K5-F9           &  15,4$\dagger$,TW \\
\noalign{\smallskip}                                                                          
\hline\hline                                                                                 
\end{tabular}                  
References: $^{1}$\citet{jeffery26}, $^{2}$Dorsch et al. in prep., $^{3}$\citet{stroeer07}, $^{4}$\citet[][$\dagger$ marks non-detections]{viscasillas24}, $^{5}$\citet{luo21}, $^{6}$\citet{lei23}, $^{7}$\citet{luo19}, $^{8}$\citet{li26}, $^{9}$\citet{latour26}, $^{10}$\citet{hirsch09}, $^{11}$\citet{lisker05}, $^{12}$\citet{nemeth12}, $^{13}$\citet{krticka24}, $^{14}$\citet{geier13a}, $^{15}$\citet{geier11}.
\end{table}

\end{appendix}

\end{document}